\documentclass[a4paper,11pt]{article}
\usepackage{jheppub}
\usepackage{float}
\usepackage{booktabs}     %
\usepackage[T1]{fontenc}
\usepackage{slashed}
\usepackage{enumitem}

\allowdisplaybreaks[2]
\newcommand{\nn}{\nonumber \\}
\newcommand{\as}{\alpha_s}

\newcommand{\eps}{\epsilon}

\def\MSbar{\overline{\mathrm{MS}}}
\newcommand{\Hbb}{H\to b\bar{b}}

\newcommand{\FT}{Feynman--'t\,Hooft}
\newcommand{\aze}{\alpha(0)}
\newcommand{\amz}{\alpha(M_Z^2)}

\newcommand{\thw}{\theta_{\text{W}}}
\newcommand{\cw}{c_{\text{W}}}
\newcommand{\sw}{s_{\text{W}}}
\newcommand{\mO}{ \mathcal{O}}
\newcommand{\hGa}{\hat{\Gamma}}
\newcommand{\hSig}{\hat{\Sigma}}
\newcommand{\Mbar}{\overline{M}}
\newcommand{\Gabar}{\overline{\Gamma}}
\newcommand{\re}{\text{Re}\,}
\newcommand{\im}{\text{Im}\,}
\newcommand{\MeV}{~\text{MeV}}

\newcommand{\slp}{\slashed{p}}
\newcommand{\LL}{\mathrm{L}}
\newcommand{\RR}{\mathrm{R}}
\newcommand{\mS}{\mathrm{S}}
\newcommand{\Pt}{\mathrm{t}}

\newcommand{\TT}{\mathrm{T}}       %

\newcommand{\PL}{P_{\LL}}
\newcommand{\PR}{P_{\RR}}
\newcommand{\PH}{\mathrm{H}}       %
\newcommand{\PW}{\mathrm{W}}       %
\newcommand{\PZ}{\mathrm{Z}}       %
\newcommand{\PA}{\mathrm{A}}       %
\newcommand{\Pf}{f}                %

\title{\boldmath 
Electroweak Renormalization to Two Loops 
}

\author[a]{Long Chen,}
\author[b]{Xiang Chen,}
\author[c]{Ayres Freitas,}
\author[a]{Hong-Yang Han,}
\author[d,a]{Zhe Li,}
\author[e,f]{Yan-Qing Ma,}
\author[f]{Ao Tan}

\affiliation[a]{School of Physics, Shandong University, Jinan, Shandong 250100, China}
\affiliation[b]{Physik-Institut, Universit\"at Z\"urich, Winterthurerstrasse 190, CH-8057 Z\"urich, Switzerland}
\affiliation[c]{Pittsburgh Particle-physics Astro-physics \& Cosmology Center (PITT PACC), Department of Physics \& Astronomy, University of Pittsburgh, Pittsburgh, PA 15260, USA}
\affiliation[d]{Zhejiang Institute of Modern Physics, School of Physics, Zhejiang University, Hangzhou 310027, China}
\affiliation[e]{School of Physics, Peking University, Beijing 100871, China}
\affiliation[f]{Center for High Energy Physics, Peking University, Beijing 100871, China}

\emailAdd{longchen@sdu.edu.cn}
\emailAdd{xiang.chen@physik.uzh.ch}
\emailAdd{afreitas@pitt.edu}
\emailAdd{hhyang7@mail.sdu.edu.cn}
\emailAdd{lizhep@sdu.edu.cn}
\emailAdd{yqma@pku.edu.cn}
\emailAdd{tanao@stu.pku.edu.cn}

\abstract{
We present the complete on-shell renormalization constants of the electroweak sector of the Standard Model at the two-loop level, formulated in conventions suitable for practical calculations of radiative electroweak corrections. 
Complex-pole conditions are consistently expanded about real-valued parameters and kinematics, and the (re)normalization of unstable boson and fermion fields is specified separately to allow the direct treatment of scattering amplitudes with external unstable particles. 
The resulting counterterms include lower-order products, neutral-field mixing, and absorptive contributions, with charged-fermion masses retained. 
The electric charge is renormalized in the on-shell Thomson limit, and the charge counterterms are provided for either $\alpha(0)$ or $\alpha(M_Z^2)$ as the input coupling.
Additionally the two-loop renormalization constant for the modified minimally-subtracted electromagnetic coupling $\bar{\alpha}$ is explicitly presented in the spontaneously symmetry broken phase, with the dependence on the masses of the weak gauge bosons, the quarks, and the leptons. 
As a benchmark application of the newly derived two-loop renormalizations, we report the complete next-to-next-to-leading-order electroweak and mixed QCD-electroweak corrections to the Higgs decay into bottom quarks.
}

\keywords{}

\begin{document}
\preprint{ZU-TH 60/26}
\maketitle
\flushbottom

\section{Introduction}
\label{sec:Intro}

The Standard Model (SM) for particle physics is a multiplicatively-renormalizable quantum field theory based on the (chiral) gauge group $\mathrm{SU}_C(3) \otimes \mathrm{SU}_L(2) \otimes \mathrm{U_Y}(1)$ with spontaneous electroweak symmetry breaking by the non-zero vacuum condensation of the Higgs field.
Much of its predictive power lies in the celebrated multiplicative renormalizability~\cite{tHooft:1971qjg,tHooft:1972tcz,Lee:1972fj,Lee:1972ocr,Lee:1972yfa,Weinberg:1971fb,Fujikawa:1972fe,Weinberg:1973ew,Weinberg:1973ua,Ross:1973fp,Costa:1977pd,Aoki:1982ed}, which among many other things ensures that the total number of parameters to be determined experimentally for this theory is fixed, as was well demonstrated in the successful descriptions of the measurements at LEP and SLC~\cite{ALEPH:2005ab,ALEPH:2013dgf}.
Renormalization in the electroweak (EW) sector of the SM is much more involved than in the sector of Quantum Chromodynamics (QCD), due to the chiral interactions with fermions, the impact of EW symmetry breaking and the treatment of unstable particles, as well as mixing among gauge bosons of different gauge groups

Since the discovery of the Higgs boson~\cite{ATLAS:2012yve,CMS:2012qbp}, measurements of its couplings at the LHC~\cite{ATLAS:2022vkf,CMS:2022dwd} have extended the tests of the SM to the scalar sector, which is responsible for EW symmetry breaking.
Matching the precision of these measurements requires higher-order corrections in both QCD and the EW theory~\cite{Huss:2022ful,Huss:2025nlt}, and the projected uncertainties of the Higgs couplings at the high-luminosity LHC~\cite{Cepeda:2019klc} are often dominated by those of the SM predictions~\cite{deBlas:2025gyz}.
Proposed $e^{+}e^{-}$ colliders~\cite{CEPCStudyGroup:2018ghi,CEPCStudyGroup:2025kmw,FCC:2025lpp,ILCInternationalDevelopmentTeam:2022izu,CLICdp:2018cto} would measure many of these couplings and the EW precision observables (EWPOs) well beyond the precision of the high-luminosity LHC and of LEP and SLC, respectively, so that higher-order perturbative predictions, in particular with multi-loop EW corrections, are needed~\cite{Blondel:2018mad,Freitas:2019bre,Heinemeyer:2021rgq,deBlas:2026vrz}.

Next-to-leading-order (NLO) EW calculations, mostly in the on-shell (OS) renormalization scheme~\cite{Ross:1973fp,Sirlin:1980nh,Aoki:1982ed,Bohm:1986rj,Hollik:1988ii,Denner:1991kt}, have been automated~(see \emph{e.g.} refs.~\cite{Hahn:2000kx,Actis:2016mpe,Kallweit:2014xda,Buccioni:2019sur,Cullen:2014yla,Frederix:2018nkq,Schonherr:2017qcj}) using standard one-loop and real-radiation techniques~\cite{tHooft:1978jhc,Passarino:1978jh,Denner:2005nn,Ossola:2006us,Hahn:1998yk,vanHameren:2010cp,Denner:2016kdg,Ellis:2007qk,Catani:1996vz,Catani:2002hc,Dittmaier:1999mb,Frixione:1995ms,Harris:2001sx} and cover LHC processes with up to eight final-state particles~\cite{Denner:2021hqi,Denner:2023eti} (see ref.~\cite{Denner:2019vbn} for a review).
At two loops, the complete EW corrections to the $W$-boson mass and the $Z$-pole observables are known~\cite{Awramik:2003rn,Awramik:2006uz,Dubovyk:2018rlg,Dubovyk:2019szj}, together with partial three-loop corrections~\cite{Chen:2020xzx,Chen:2020xot,Dubovyk:2026nhx}.
Beyond the EWPOs, the mixed QCD--EW corrections of $\mO(\alpha\as)$ are known for $ZH$~\cite{Gong:2016jys,Sun:2016bel}, $ZZ$~\cite{Li:2023jxd}, $W^{+}W^{-}$~\cite{Li:2024dlh} and, in their virtual part, bottom-quark pair production~\cite{Devoto:2026rzz} in $e^{+}e^{-}$ annihilation, as well as for neutral-current Drell--Yan production~\cite{Bonciani:2021zzf,Armadillo:2024ncf}, and the two-loop virtual corrections for the charged-current Drell--Yan~\cite{Buonocore:2021rxx,Armadillo:2024nwk}.
At $\mO(\alpha^{2})$, by contrast, only partial or approximate results exist aside from the EWPOs.
For $e^{+}e^{-}\to ZH$, the fermionic corrections~\cite{Freitas:2022hyp,Freitas:2023iyx} and the complete but unrenormalized two-loop amplitude~\cite{Chen:2022mre} are known.
For Drell--Yan production, the fermionic virtual corrections~\cite{Freitas:2025vax,Armadillo:2026wdb}, QED corrections~\cite{deFlorian:2018wcj,Armadillo:2025mfx} and the two-loop bosonic electroweak corrections~\cite{Usovitsch:2026xfr} are available.

\bigskip
The complexity of two-loop EW calculations arises not only from evaluating a large number of loop amplitudes with multiple mass scales, but also from performing the ultraviolet renormalization, which is considerably more involved than in QED and QCD.
NNLO EW corrections for a single scattering process, such as those mentioned above, can involve tens of thousands of diagrams and hundreds of integral families, and the analytic or numerical evaluation of the latter.
EW symmetry breaking introduces the need (or possibility) to renormalize the Higgs vacuum expectation value, the photon--$Z$ mixing, and the gauge-fixing terms involving Goldstone fields (see appendix~\ref{sec:gauge_fixing} for details). Furthermore, massive $W$/$Z$ bosons and top quarks have sizeable decay widths, which move the propagator poles into the complex plane and require special care in the renormalization procedure.

Additionally, the presence of chiral interactions in the EW sector raises the problem of finding a consistent regularization prescription that upholds all fundamental symmetries of the SM. The widely used Dimensional Regularization (DR) scheme~\cite{tHooft:1972tcz,Bollini:1972ui} has been known from the beginning to encounter a technical issue when there are chiral interactions in the theory that feature intrinsic 4-dimensional objects like $\gamma_5$~\cite{tHooft:1972tcz}. 
(We refer to, \emph{e.g.}~refs.~\cite{Bardeen:1972vi,Chanowitz:1979zu,Gottlieb:1979ix,Abdelhafiz:1986jh,Buras:1989xd,Korner:1991sx,Kreimer:1993bh,Jegerlehner:2000dz,Cornella:2022hkc,Chen:2023lus,Belusca-Maito:2023wah,Chen:2024hlv} for dedicated discussions on this.)
Fortunately, as far as two-point self-energy functions up to two loops in the SM are concerned --- from which all renormalization constants derived in this work are extracted --- it is possible to use an anticommuting $\gamma_{5}$ in DR: 
the contributing two-point propagator diagrams that may call for non-trivial treatment of such a $\gamma_{5}$ must have at least two closed fermion chains with an odd number of $\gamma_{5}$ each, which first occurs at three-loop order in self-energies.

Existing formulations of two-loop EW renormalization differ in their parameter definitions, tadpole prescriptions and field normalizations, in the kinematics at which the self-energies are evaluated, and in their scope.
Two-loop OS calculations of EWPOs expand the $W$ and $Z$ complex-pole conditions about the real axis to obtain the required mass counterterms and field (re)normalizations~\cite{Freitas:2002ja,Awramik:2002vu,Hollik:2005va}.
Partial two-loop OS charge counterterms have been obtained in the conventional formalism~\cite{Freitas:2002ja,Awramik:2002vu,Actis:2006rb} and, together with the modified minimal-subtraction ($\MSbar$) coupling, in the background-field method (BFM)~\cite{Degrassi:2003rw}.
The prescriptions for OS charge counterterms in BFM and $R_{\xi}$ gauges were derived in ref.~\cite{Dittmaier:2021loa}.
refs.~\cite{Actis:2006ra,Actis:2006rb,Actis:2006rc} lay out a two-loop framework of $\MSbar$ counterterms and renormalization equations relating the parameters to the complex poles, with the self-energies evaluated at or expanded about these poles.
Two-loop relations of $\MSbar$ parameters to complex-pole masses have been derived in the Fleischer--Jegerlehner tadpole scheme~\cite{Fleischer:1980ub,Jegerlehner:2001fb,Jegerlehner:2002em,Kniehl:2015nwa,Kniehl:2016enc} or without tadpoles in the Landau gauge~\cite{Martin:2014cxa,Martin:2015lxa,Martin:2015rea,Martin:2016xsp,Martin:2019lqd}, and to real-pole masses in the \FT{} gauge~\cite{Degrassi:2014sxa}. 
None of the above works gives a complete set of two-loop OS renormalization constants.

Unstable-boson fields have been normalized by unit residue at the complex pole~\cite{Passarino:2010qk}, or by relating the width to the absorptive part of the self-energy at the pole mass~\cite{Kniehl:2000kk,Nekrasov:2001nh,Kniehl:2001ch,Freitas:2014hra}.
For unstable fermions, unit residues require incoming and outgoing wave-function factors not related by Hermitian conjugation~\cite{Espriu:2002xv,Bharucha:2012nx,Denner:2019vbn}, whereas with a Hermitian field renormalization one has to relax the normalization condition, \emph{e.g.} requiring it only for the moduli of the chiral residues~\cite{Kniehl:2008cj}.

On the other hand, the complex-mass scheme (CMS) for EW renormalization~\cite{Denner:1999gp,Denner:2005fg,Denner:2006ic} describes processes with stable external particles gauge-invariantly in both resonant and non-resonant regions and has become an established treatment of unstable particles in NLO calculations~\cite{Denner:2005fg,Denner:2019vbn}.
Beyond NLO, the scheme has been formulated at two loops~\cite{Actis:2006rc}, extended to $\mO(\alpha\as)$~\cite{Dittmaier:2020vra} and, with a complex charge, used to compute all two-loop OS renormalization constants of the SM~\cite{Dradi:2026fay} and the fermionic two-loop virtual corrections to neutral-current Drell--Yan production~\cite{Armadillo:2026wdb}.
Complex masses and couplings invalidate the standard cutting rules, but the resulting unitarity-violating terms are claimed to remain beyond the order of the calculation~\cite{Denner:2005fg,Denner:2014zga,Denner:2019vbn}.
However, the imaginary part of the renormalized charge must be kept, so that combining virtual and real corrections requires an additional prescription~\cite{Denner:2019vbn,Armadillo:2026wdb}. %
Moreover, the loop integrals must then be evaluated with complex masses and, in the counterterms, at complex squared momenta on the unphysical Riemann sheet, which complicates their computation~\cite{Actis:2008uh,Denner:2019vbn,Armadillo:2026wdb}.

\bigskip
In this work we present the complete and ready-to-use results for renormalization of the EW sector of the SM through two loops in a systematic choice of conventions for independent parameters, fields and self-energies, consistently expanded and truncated to facilitate practical fixed-order calculations of radiative electroweak corrections, which allows, in particular, direct treatment of scattering amplitudes with external unstable particles. 
For the unstable particles $W$, $Z$ and Higgs bosons and the top quark, we define their renormalized masses by the gauge-independent complex poles of their propagators~\cite{Gambino:1999ai,Kniehl:2008cj}, and expand about the real part of this complex pole to derive the mass counterterms in terms of real-valued input parameters~\cite{Freitas:2002ja,Dubovyk:2026nhx}. 
Since unstable particles cannot be technically asymptotic states, there is some freedom in defining a renormalization scheme for their field strengths, and we provide the two-loop field constants for three prescriptions for the bosons and for two prescriptions for the top quark. 
For some of these prescriptions with real field constants, the loop corrections to the propagator residue cannot be fully absorbed in the field renormalization constant, and we give explicit results for the terms left in the amplitudes. 
All self-energies in our renormalization constants are evaluated at real momenta, and the masses, mass counterterms and couplings are real, so that, unlike in the CMS~\cite{Denner:1999gp,Denner:2005fg,Denner:2019vbn,Armadillo:2026wdb}, no loop integrals with complex masses arise and, among the renormalization constants, only the (external) field constants can be complex.
To our knowledge, for a unit quark-mixing matrix, a complete set of two-loop OS mass, field and charge renormalization constants of the SM that is evaluated at real kinematics %
has not been published.

The remainder of this paper is organized as follows.
Section~\ref{sec:OSrenormalizaiton} formulates the mass and field renormalization of stable and unstable particles.
Section~\ref{sec:charge} treats the electric charge, the input-parameter schemes and the $\MSbar$ electromagnetic coupling.
Section~\ref{sec:RCs} describes the computation of the renormalization constants.
As an application of the renormalization procedure, section~\ref{sec:applications} presents the calculation and the results for $\Hbb$, and section~\ref{sec:conclusions} contains our conclusions.
The gauge fixing and the tadpole scheme are specified in appendix~\ref{app:GF-Tadpole}, the poles of the $\MSbar$ charge counterterm are checked against the $\beta$ function of the electromagnetic coupling in appendix~\ref{app:msbar-charge}, and the evaluation of the self-energy derivatives is described in appendix~\ref{app:self-energy-derivatives}.

\section{On-shell electroweak renormalization through two loops}
\label{sec:OSrenormalizaiton}

This section is devoted to a detailed exposition of our systematic extension of the OS renormalization of the EW sector to the two-loop level. We build on the one-loop renormalization framework of refs.~\cite{Denner:1991kt,Denner:2019vbn}, but in contrast to these works we define the masses and field normalizations of unstable particles through the complex poles of their propagators, specify their field normalizations separately, and subsequently expand about the real part of this complex pole to derive the mass and field counterterms in terms of real-valued input parameters to two loops.
The renormalization of the electric charge is discussed separately in section~\ref{sec:charge}.

\subsection{Parameters, fields and conventions}
\label{sec:conventions}

The independent renormalized parameters of the EW sector are chosen as
\begin{equation}
\alpha,\quad M_{\PW},\quad M_{\PZ},\quad M_{\PH},\quad m_{\Pf},
\label{eq:input-parameters}
\end{equation}
where $\alpha=e^{2}/(4\pi)$ is the electromagnetic coupling, and $m_{\Pf}$ denotes the masses of the charged leptons and quarks.
Throughout this work, neutrino masses are neglected, the quark-mixing matrix is set to the identity, and CP conservation is assumed.
Consequently, all couplings are real, and the fermion two-point functions are flavour diagonal. 
For unstable particles, the masses are defined through the complex poles of their propagators, as detailed in sections~\ref{sec:unstable-bosons} and~\ref{sec:unstable-fermions}.
With this choice of parameters~\eqref{eq:input-parameters}, the weak mixing angle is not an independent input parameter of the SM, but is defined through the renormalized gauge-boson masses to all orders~\cite{Sirlin:1980nh},
\begin{equation}
\cw^{2}=\frac{M_{\PW}^{2}}{M_{\PZ}^{2}},\qquad \sw^{2}=1-\cw^{2},
\label{eq:weak-angle-definition}
\end{equation}
where $\cw\equiv\cos\thw$ and $\sw\equiv\sin\thw$.
The same relation holds for their bare counterparts, $c_{\PW,0}^{2}=M_{\PW,0}^{2}/M_{\PZ,0}^{2}$, so that the counterterms of $\cw$ and $\sw$ are fixed by the $W/Z$-mass counterterms order by order.

Bare parameters, denoted by a subscript $0$, are related to their renormalized counterparts by
\begin{align}
M_{\PH,0}^{2}={}&M_{\PH}^{2}+\delta M_{\PH}^{2}, &
M_{\PZ,0}^{2}={}&M_{\PZ}^{2}+\delta M_{\PZ}^{2}, &
e_{0}={}&Z_{e}\,e=(1+\delta Z_{e})\,e, \nn
M_{\PW,0}^{2}={}&M_{\PW}^{2}+\delta M_{\PW}^{2}, &
m_{\Pf,0}={}&m_{\Pf}+\delta m_{\Pf},
\label{eq:bare-parameters}
\end{align}
The bare Higgs, charged gauge-boson and chiral fermion fields are renormalized multiplicatively by the field-renormalization constants (field constants for short) $Z_{\PH}$, $Z_{\PW}$ and $Z^{\LL/\RR}_{\Pf}$,
\begin{equation}
H_{0}=Z_{\PH}^{1/2}H,
\qquad
W^{\pm}_{0}=Z_{\PW}^{1/2}W^{\pm},
\qquad
f^{\LL/\RR}_{0}=\big(Z^{\LL/\RR}_{\Pf}\big)^{1/2}f^{\LL/\RR},
\label{eq:bare-fields}
\end{equation}
with $f^{\LL}=\PL f$ and $f^{\RR}=\PR f$, where $\PL=(1-\gamma_{5})/2$ and $\PR=(1+\gamma_{5})/2$.
The photon and the $Z$ fields, mixing under renormalization, are parametrized as~\cite{Denner:1991kt,Denner:2019vbn}
\begin{equation}
\begin{pmatrix} Z_{0} \\ A_{0} \end{pmatrix}
=
\begin{pmatrix}
Z_{\PZ\PZ}^{1/2} & \frac{1}{2}\delta Z_{\PZ\PA} \\
\frac{1}{2}\delta Z_{\PA\PZ} & Z_{\PA\PA}^{1/2}
\end{pmatrix}
\begin{pmatrix} Z \\ A \end{pmatrix}.
\label{eq:bare-neutral-fields}
\end{equation}
We denote the entries of this matrix by $Z^{1/2}_{ij}$ ($i,j=\PZ,\PA$); the diagonal entries are expanded as in eq.~\eqref{eq:field-factor-expansion}, whereas the off-diagonal entries are linear in $\delta Z_{\PZ\PA}$ and $\delta Z_{\PA\PZ}$ by definition.

For a counterterm or a self-energy $X$, the subscript $(n)$ denotes its $n$-loop EW contribution, $X_{(n)}=\mO(\alpha^{n})$. %
Through two loops, the parameter counterterms and the field constants are expanded as
\begin{align}
\delta X={}&\delta X_{(1)}+\delta X_{(2)}+\mO(\alpha^{3}),
&&\delta X\in\{\delta Z_{e},\delta M^{2}_{i},\delta m_{\Pf},\delta Z_{\PA\PZ},\delta Z_{\PZ\PA}\},\nn
\mathcal{Z}={}&1+\delta\mathcal{Z}_{(1)}+\delta\mathcal{Z}_{(2)}+\mO(\alpha^{3}),
&&\mathcal{Z}\in\{Z_{\PH},Z_{\PW},Z_{\PA\PA},Z_{\PZ\PZ},Z^{\LL}_{\Pf},Z^{\RR}_{\Pf}\}.
\label{eq:counterterm-expansion}
\end{align}
where $i=\PH,\PW,\PZ$.
The corresponding field factors are expanded as
\begin{align}
\label{eq:field-factor-expansion}
\mathcal{Z}^{1/2}={}&1+\frac{1}{2}\delta\mathcal{Z}_{(1)}+\frac{1}{2}\delta\mathcal{Z}_{(2)}-\frac{1}{8}\big(\delta\mathcal{Z}_{(1)}\big)^{2}+\mO(\alpha^{3}), %
\end{align}
where the quadratic term follows from the perturbative expansion of the square root. %

The Dyson resummation of the renormalized self-energies $\hSig$ gives the full connected propagators of the Higgs boson and of the gauge bosons,
\begin{align}
G_{\PH}(k)={}&\frac{i}{k^{2}-M_{\PH}^{2}+\hSig_{\PH}(k^{2})},\nn
G^{\mu\nu}_{\PW}(k)={}&\frac{-i\,P^{\mu\nu}_{\TT}(k)}{k^{2}-M_{\PW}^{2}+\hSig^{\TT}_{\PW}(k^{2})}+P^{\mu\nu}_{\LL}(k)\,G^{\LL}_{\PW}(k^{2}),\nn
G^{\mu\nu}_{VV^{\prime}}(k)={}&-i\,P^{\mu\nu}_{\TT}(k)\,\big[\mathcal{K}^{-1}(k^{2})\big]_{VV^{\prime}}+P^{\mu\nu}_{\LL}(k)\,G^{\LL}_{VV^{\prime}}(k^{2}),
\qquad V,V^{\prime}=\PZ,\PA,
\label{eq:full-propagators}
\end{align}
where in the basis $(\PZ,\PA)$ of eq.~\eqref{eq:bare-neutral-fields}, $\mathcal{K}$ denotes the symmetric matrix
\begin{equation}
\mathcal{K}(s)
=
\begin{pmatrix}
\mathcal{K}_{\PZ\PZ}
 & \mathcal{K}_{\PZ\PA}\\
\mathcal{K}_{\PA\PZ}
 & \mathcal{K}_{\PA\PA}
 \end{pmatrix}
\equiv
\begin{pmatrix}
s-M_{\PZ}^{2}+\hSig^{\TT}_{\PZ\PZ}(s) & \hSig^{\TT}_{\PA\PZ}(s)\\
\hSig^{\TT}_{\PA\PZ}(s) & s+\hSig^{\TT}_{\PA\PA}(s)
\end{pmatrix},
\qquad s=k^{2}.
\label{eq:neutral-inverse-propagator}
\end{equation}
With the transverse and longitudinal projectors $P^{\mu\nu}_{\TT}(k)=g^{\mu\nu}-k^{\mu}k^{\nu}/k^{2}$ and $P^{\mu\nu}_{\LL}(k)=k^{\mu}k^{\nu}/k^{2}$, the gauge-boson self-energies are decomposed as $\hSig^{\mu\nu}_{VV^{\prime}}(k)=P^{\mu\nu}_{\TT}(k)\,\hSig^{\TT}_{VV^{\prime}}(k^{2})+P^{\mu\nu}_{\LL}(k)\,\hSig^{\LL}_{VV^{\prime}}(k^{2})$ for $V,V^{\prime}=\PZ,\PA$ and $V=V^{\prime}=\PW$, with $\hSig^{\TT}_{\PW}\equiv\hSig^{\TT}_{\PW\PW}$.
The decomposition of the gauge-boson propagating functions into transverse and longitudinal parts follows from Lorentz covariance.
Since $k\cdot\varepsilon(k)=0$ for physical polarization vectors $\varepsilon(k)$, the gauge-dependent longitudinal parts do not enter the OS conditions\footnote{In the $R_{\xi}$ gauge, the longitudinal parts $G^{\LL}$ are diagonal at tree level and equal to $-i\,\xi_{V}/(k^{2}-\xi_{V}M_{V}^{2})$ for $V=\PW,\PZ,\PA$ with $M_{\PA}=0$, where $\xi_{V}=1$ in \FT{} gauge and $\xi_{V}\to0$ in Landau gauge.}. 
The Feynman diagrams of self-energies $\hSig$ are one-particle irreducible w.r.t.~the propagators present at the corresponding tree-level expressions. 
Expressing the photon component in terms of the $Z$ component in the coupled two-point equations and substituting it back gives,%
\begin{equation}
\big[\mathcal{K}^{-1}(s)\big]_{\PZ\PZ}=\frac{1}{s-M_{\PZ}^{2}+\hSig^{\mathrm{eff}}_{\PZ}(s)},\qquad
\hSig^{\mathrm{eff}}_{\PZ}(s)=\hSig^{\TT}_{\PZ\PZ}(s)-\frac{\big[\hSig^{\TT}_{\PA\PZ}(s)\big]^{2}}{s+\hSig^{\TT}_{\PA\PA}(s)}.
\label{eq:effective-z-self-energy}
\end{equation}
Since the transition self-energy starts at one loop, the mixing term starts at two loops, where it reduces to $-[\hSig^{\TT}_{\PA\PZ,(1)}(s)]^{2}/s$; it is a complex quantity, not its absolute square. 
The pole and residue conditions of section~\ref{sec:unstable-bosons} apply to the $Z$ boson with $\hSig\to\hSig^{\mathrm{eff}}_{\PZ}$~\cite{Freitas:2002ja,Chen:2020xzx}.
Here and in the following, $\hSig_{\PH}$, $\hSig^{\TT}_{\PW}$, the entries $\hSig^{\TT}_{VV^{\prime}}$ (and $\hSig_{\Pf}$ defined in~\eqref{eq:fermion-sefl-energy} below) are one-particle-irreducible (1PI) renormalized self-energies, \emph{i.e.} they comprise the 1PI loop diagrams with two external lines and the corresponding counterterms. On the other hand, $\hSig^{\mathrm{eff}}_{\PZ}$ by construction also contains one-particle-reducible contributions from the last term in eq.~\eqref{eq:effective-z-self-energy}.

With the renormalized fermion self-energy decomposed into left-handed, right-handed and scalar components, the fermion propagator reads
\begin{align}
G_{\Pf}(p)={}&\frac{i}{\slp-m_{\Pf}+\hSig_{\Pf}(p)}
\equiv
i\,\frac{N_{\Pf}(p)}{D_{\Pf}(p^{2})} \nn
={}&
i\frac{\slp\PL\big[1+\hSig^{\LL}_{\Pf}(p^{2})\big]+\slp\PR\big[1+\hSig^{\RR}_{\Pf}(p^{2})\big]+m_{\Pf}\big[1-\hSig^{S}_{\Pf}(p^{2})\big]}
{p^{2}\big[1+\hSig^{\LL}_{\Pf}(p^{2})\big]\big[1+\hSig^{\RR}_{\Pf}(p^{2})\big]-m_{\Pf}^{2}\big[1-\hSig^{S}_{\Pf}(p^{2})\big]^{2}}
\label{eq:fermion-propagator}
\end{align}
with
\begin{align}
\hSig_{\Pf}(p)={}&\slp\PL\hSig^{\LL}_{\Pf}(p^{2})+\slp\PR\hSig^{\RR}_{\Pf}(p^{2})+m_{\Pf}\hSig^{S}_{\Pf}(p^{2}),
\label{eq:fermion-sefl-energy}
\end{align}
where $N_{\Pf}$ is obtained from the denominator of the first parametric form by reversing the sign of the terms proportional to $m_{\Pf}$, and the last form follows from $\PL\slp=\slp\PR$.
CP conservation imposed here excludes a pseudoscalar component.

\medskip
Here and below we will use $\Sigma_{(n)}$ to denote self-energies at $n$-loop order with only the sub-divergences featuring explicit lower-order loop amplitudes subtracted, the \textit{subloop-subtracted} (unhatted) self-energies.   
More specifically, at two loops, $\Sigma_{(2)}$ contains the genuine two-loop 1PI diagrams and the one-loop diagrams with one-loop counterterm insertions. 
The fully subtracted or renormalized (hatted) self-energy $\hSig_{(2)}$ additionally incorporates the local two-point counterterm, which consists of two-loop constants and of products of one-loop constants, such that $\hSig_{(2)}$ is ultraviolet finite.
$\Sigma^{\prime}_{(n)}(k^2)$ with a prime denotes the derivative of the un-primed $\Sigma_{(n)}(k^2)$ with respect to $k^2$.
Ultraviolet and infrared singularities are regularized dimensionally in $D=4-2\eps$ dimensions, including the infrared-divergent derivatives of self-energies on the propagator-mass shell, where the threshold of photon or gluon emission lies.
Most of this article is concerned with two-loop EW corrections, but the mixed QCD--EW counterterms can be obtained from the EW two-loop renormalization formulas using the corresponding subloop-subtracted mixed-order self-energies and mixed products of one-loop quantities. Where applicable, we use the subscript (1,1) to denote mixed EW--QCD two-loop corrections, \emph{e.g.} $\delta Z_{e,(1,1)}$ is the $\mO(\alpha\as)$ charge counterterm.
Throughout this article, we adopt the convention that tadpole diagrams are cancelled by tadpole counterterms \cite{Denner:1991kt}, see appendix~\ref{app:GF-Tadpole} for details.

\subsection{Renormalization of stable particles}
\label{sec:stable}

For stable particles, the OS renormalization conditions for mass and field strengths are defined by:
\begin{enumerate}[label=(\roman*)]
\item the propagator has a pole at the renormalized mass;
\item the residue of the propagator at this pole is unity;
\item neutral gauge fields do not mix for on-shell momenta.
\end{enumerate}
The first two conditions determine the mass counterterms and diagonal field-renormalization constants, while the third fixes the off-diagonal constants in eq.~\eqref{eq:bare-neutral-fields}.

For the neutral gauge bosons, we impose conditions~(ii) and~(iii) on the real parts of the two-point functions in~\eqref{eq:neutral-inverse-propagator}, requiring vanishing the real part of the mixing matrix element~$\hSig^{\TT}_{\PA\PZ}$ at the photon pole and at the real reference point $s=M_{\PZ}^{2}$, together with unit photon residue:
\begin{align}
&&\re\hSig^{\TT}_{\PA\PZ}(0)=0,
&&
\re\hSig^{\TT}_{\PA\PZ}(M_{\PZ}^{2})=0.
&&\re\hSig^{\TT\prime}_{\PA\PA}(0)=0.
\label{eq:neutral-mixing-conditions}
\end{align}
These three conditions fix $\delta Z_{\PZ\PA}$, $\delta Z_{\PA\PZ}$ and $\delta Z_{\PA\PA}$, respectively\footnote{
The second condition in eq.~\eqref{eq:neutral-mixing-conditions}, in particular, affects not only the stable photon but also the unstable $Z$ boson.
Similar to the discussion in section~\ref{sec:unstable-bosons}, there is some ambiguity in the choice of the renormalization condition.
Other options would be, for example, $\re\hSig^{\TT}_{\PA\PZ}(s_{\PZ})=0$ or $\hSig^{\TT}_{\PA\PZ}(s_{\PZ})=0$, where $s_{\PZ}= \Mbar_{\PZ}^{2}-i \Mbar_{\PZ} \Gabar_{\PZ}$, but we do not explore these further here.
When the $Z$ boson is treated as unstable in the following text, the second condition is imposed at $s=\re s_{\PZ}$.
}.
No photon mass counterterm is needed since QED U(1)-gauge invariance forbids a contribution to the photon mass at any loop order. 
Expanding the renormalization conditions~\eqref{eq:neutral-mixing-conditions} through $\mathcal{O}(\alpha^2)$ leads to the following equations for the two-loop counterterm coefficients: 
\begin{align}
\delta Z_{\PA\PA,(2)}={}&-\re\Sigma^{\TT\prime}_{\PA\PA,(2)}(0)-\frac{1}{4}\big(\delta Z_{\PZ\PA,(1)}\big)^{2},\nn
\delta Z_{\PZ\PA,(2)}={}&\frac{2\,\re\Sigma^{\TT}_{\PA\PZ,(2)}(0)}{M_{\PZ}^{2}}
-\frac{\delta M^{2}_{\PZ,(1)}}{M_{\PZ}^{2}}\,\delta Z_{\PZ\PA,(1)}-\frac{1}{2}\,\re\delta Z_{\PZ\PZ,(1)}\,\delta Z_{\PZ\PA,(1)},\nn
\delta Z_{\PA\PZ,(2)}={}&-\frac{2\,\re\Sigma^{\TT}_{\PA\PZ,(2)}(M_{\PZ}^{2})}{M_{\PZ}^{2}}
+\frac{\delta M^{2}_{\PZ,(1)}}{M_{\PZ}^{2}}\,\delta Z_{\PZ\PA,(1)}-\frac{1}{2}\,\delta Z_{\PA\PA,(1)}\,\delta Z_{\PA\PZ,(1)}.
\label{eq:neutral-two-loop-constants}
\end{align}
Imposing the mixing condition~\eqref{eq:neutral-mixing-conditions} at the complex $Z$ pole instead, as in ref.~\cite{Chen:2020xzx}, defines a different field convention, and the resulting finite shift of $\delta Z_{\PA\PZ,(2)}$ must also be consistently applied in the vertex counterterms.

\bigskip
For massive stable fermions whose self-energies have no absorptive parts at $p^{2}=m_{\Pf}^{2}$, the pole and residue conditions applied to the propagator~\eqref{eq:fermion-propagator} read
\begin{equation}
D_{f}(m_{f}^{2})=0,\qquad
\label{eq:stable-fermion-pole-conditions}
\end{equation}
and
\begin{equation}
R_{\LL}\equiv
\frac{1+\hSig_{\Pf}^{\RR}(m_{f}^{2})}{D_{f}'(m_{f}^{2})}=1,
\quad
R_{\RR}\equiv
\frac{1+\hSig_{\Pf}^{\LL}(m_{f}^{2})}{D_{f}'(m_{f}^{2})}=1,
\quad
R_{S}\equiv\frac{m_{f}\big[1-\hSig^{S}_{f}(m_{f}^{2})\big]}{m_{f}D^{\prime}_{f}(m_{f}^{2})}=1,
\label{eq:stable-fermion-residue-conditions}
\end{equation}
where the first two relations normalize the coefficients of $\slp\PR$ and $\slp\PL$ in $N_{\Pf}/D^{\prime}_{\Pf}$, whose index labels the propagating chirality.
The scalar part of the residue $R_{\mathrm{S}}$ then follows when utilizing the pole condition in eq.~\eqref{eq:stable-fermion-pole-conditions}, which implies $1-\hSig^{S}_{\Pf}=\sqrt{(1+\hSig_{\Pf}^{\LL})(1+\hSig_{\Pf}^{\RR})}$ at $p^{2}=m_{\Pf}^{2}$, so that $(1-\hSig^{S}_{\Pf})/D^{\prime}_{\Pf}=\sqrt{R_{\LL}R_{\RR}}=1$.

We introduce the shorthand
\begin{equation}
\Sigma^{M}_{\Pf}\equiv\Sigma^{\LL}_{\Pf}+\Sigma^{\RR}_{\Pf}+2\Sigma^{S}_{\Pf}, 
\label{eq:sigmaM}
\end{equation}
likewise for $\hSig^{M}_{\Pf}$, with $\hSig^{M\prime}_{\Pf}=\Sigma^{M\prime}_{\Pf}$, since the local counterterms do not depend on $p^{2}$.
Then, to all orders, the pole and residue conditions~\eqref{eq:stable-fermion-pole-conditions} and~\eqref{eq:stable-fermion-residue-conditions} are equivalent to
\begin{equation}
\re\hSig^{M}_{\Pf}(m_{\Pf}^{2})=0,
\qquad
\re\hSig^{\LL/\RR}_{\Pf}(m_{\Pf}^{2})+m_{\Pf}^{2}\,\re \Sigma^{M\prime}_{\Pf}(m_{\Pf}^{2})=0.
\label{eq:fermion-on-shell-conditions}
\end{equation}
With the counterterms introduced in section~\ref{sec:conventions}, the renormalized self-energies are given by
\begin{align}
\hSig^{\LL/\RR}_{\Pf}(p^{2})=\Sigma^{\LL/\RR}_{\Pf}(p^{2})+\delta Z^{\LL/\RR}_{\Pf},
\quad
\hSig^{S}_{\Pf}(p^{2})=\Sigma^{S}_{\Pf}(p^{2})+1-\Big(1+\frac{\delta m_{\Pf}}{m_{\Pf}}\Big)\sqrt{Z^{\LL}_{\Pf}Z^{\RR}_{\Pf}}.
\label{eq:fermion-local-counterterms}
\end{align}
Plugging this into eq.~\eqref{eq:fermion-on-shell-conditions} and expanding in loop orders, the one-loop constants are found to be
\begin{equation}
\delta m_{\Pf,(1)}=\frac{m_{\Pf}}{2}\,\re\Sigma^{M}_{\Pf,(1)}(m_{\Pf}^{2}),
\qquad
\delta Z^{\LL/\RR}_{\Pf,(1)}=-\re\Big[\Sigma^{\LL/\RR}_{\Pf,(1)}(m_{\Pf}^{2})+m_{\Pf}^{2}\,\Sigma^{M\prime}_{\Pf,(1)}(m_{\Pf}^{2})\Big],
\label{eq:fermion-one-loop-constants}
\end{equation}
in agreement with ref.~\cite{Denner:1991kt}, and at two-loop level they are given by
\begin{align}
\delta Z^{\LL/\RR}_{\Pf,(2)}={}&-\re\Big[\Sigma^{\LL/\RR}_{\Pf,(2)}(m_{\Pf}^{2})+m_{\Pf}^{2}\,\Sigma^{M\prime}_{\Pf,(2)}(m_{\Pf}^{2})\Big],\nn
\delta m_{\Pf,(2)}={}&\frac{m_{\Pf}}{2}\,\re\Sigma^{M}_{\Pf,(2)}(m_{\Pf}^{2})
+\frac{m_{\Pf}}{8}\big(\delta Z^{\LL}_{\Pf,(1)}-\delta Z^{\RR}_{\Pf,(1)}\big)^{2}
-\frac{\delta m_{\Pf,(1)}}{2}\big(\delta Z^{\LL}_{\Pf,(1)}+\delta Z^{\RR}_{\Pf,(1)}\big).%
\label{eq:fermion-two-loop-constants}
\end{align}
When neglecting the fermion mass, or for a massless neutrino, these formulas can be applied in the limit $m_f \to 0$.

The above results apply under the stated condition of no absorptive parts on the mass shell.
With the fermion masses used here and ignoring quark mixing, the $\mu$, $\tau$, $d$ and $c$ self-energies have no physical absorptive parts at one loop, but have physical three-fermion cuts in two-loop diagrams with off-shell $W$-propagators. %
Their decay widths therefore start at $\mO(\alpha^2)$ in perturbation theory. %
In Landau gauge, the massless charged Goldstone bosons and the $k^2=0$-pole in the $W$ propagator also give rise to unphysical cuts in the one-loop chiral self-energies of the charged leptons and the $d$ and $c$ quarks.  
Their contributions cancel in the one-loop pole width but can survive in the normalization-and-gauge-dependent chiral residues, even for the stable electron. 
A systematic discussion of our renormalization prescriptions for unstable fermions is deferred to section~\ref{sec:unstable-fermions}.

\subsection{Renormalization of unstable bosons}
\label{sec:unstable-bosons}

Unlike stable particles, the Higgs, $W$ and $Z$ bosons do not appear as asymptotic one-particle states, and their resummed propagators (inverses) have no pole (\textit{zero}) on the real axis of the squared external momentum; 
the same holds for the top quark as well (section~\ref{sec:unstable-fermions}).
Their resonances are characterized instead by poles located in the complex plane of the squared external momentum $s$ away from the real $s$-axis by a finite amount related to their decay widths~\cite{Veltman:1963th,Stuart:1991xk,Sirlin:1991fd,Willenbrock:1991hu,Veltman:1992tm,Gambino:1999ai,Denner:2006ic,Denner:2014zga}.
The pole and residue conditions of section~\ref{sec:stable} therefore have to be adapted, distinguishing the position of the pole, the residue of the propagator at the pole, and the normalization of the renormalized field.

\subsubsection{Complex pole}
\label{sec:complex-pole}
For a scalar field, or for the transverse part of a vector field without mixing, we identify the renormalized squared mass $\Mbar^2$ with the real part of the complex pole $s_{p}$ and write the renormalized propagator as
\begin{equation}
\mathcal D(s)=\frac{1}{s-\Mbar^2+\hat\Sigma(s)},\qquad
\mathcal D^{-1}(s_p)=0,\qquad
s_p\equiv\Mbar^2-i\,\Mbar\,\Gabar,
\label{eq:boson-complex-pole}
\end{equation}
where $s$ is the Lorentz-invariant square of the momentum through the propagator, the pole width $\Gabar$ is real, and the overall factors and tensor structures of eq.~\eqref{eq:full-propagators} are suppressed.
Here $\hSig(s)$ stands for $\hSig_{\PH}(s)$ for the Higgs boson and for $\hSig^{\TT}_{\PW}(s)$ for the $W$ boson. %
If $\mathcal{D}(s)$ is analytic in a neighbourhood of $s_{p}$ and has a simple zero there, the propagator has the local expansion,%
\begin{equation}
\mathcal D(s)=\frac{R_p}{s-s_p}+\text{terms regular at }s=s_p\,,
\qquad
R_p=\frac{1}{1+\hat\Sigma'(s_p)}\,.
\label{eq:boson-pole-residue}
\end{equation}

The complex pole $s_{p}$ is gauge independent to all orders, and its real and imaginary parts define the mass and the width~\cite{Sirlin:1991fd,Stuart:1991xk,Willenbrock:1991hu,Veltman:1992tm,Breckenridge:1994gs,Kronfeld:1998di,Gambino:1999ai}.
The residue $R_p$, in contrast, is in general gauge dependent; only the residue of a complete resonant scattering amplitude (with external stable particles), including production and decay, is gauge independent as a whole~\cite{Gambino:1999ai,Grassi:2000dz,Grassi:2001bz}.
(It may be convenient to recall here that the on-shell field/wavefunction renormalization constant for a stable quark in QCD is gauge-dependent in general, while the full S-matrix elements are not.)
The field normalization of an unstable particle is therefore a convention, since there is no asymptotic state on which a Lehmann--Symanzik--Zimmermann condition could be imposed. 
For the photon--$Z$ system, where the two fields mix, the role of $\mathcal{D}^{-1}(s)$ is taken by $\det\mathcal{K}(s)$, whose zeros, the photon pole at $s=0$ and the $Z$ pole, are likewise gauge independent~\cite{Gambino:1999ai}.

By contrast, the conventional real-pole mass $M_{\mathrm{RP}}$, defined by $\re\mathcal{D}^{-1}(M_{\mathrm{RP}}^{2})=0$, is not protected from gauge transformations~\cite{Sirlin:1991fd,Sirlin:1991rt}. 
For real counterterms and a regular Taylor expansion about $\Mbar^{2}$ it differs from the pole mass by
\begin{equation}
M_{\mathrm{RP}}^2-\Mbar^2
=\Mbar\Gabar_{(1)}\,\im\hSig'_{(1)}(\Mbar^2)
+\mO(\alpha^3\Mbar^2).
\label{eq:real-axis-pole-difference}
\end{equation}
Since $\im\hSig^{\prime}_{(1)}(\Mbar^{2})$ receives contributions from gauge-dependent thresholds at or below the pole, $M_{\mathrm{RP}}$ is gauge dependent from two loops on~\cite{Sirlin:1991fd,Sirlin:1991rt,Passera:1996nk,Passera:1998uj,Kniehl:1998fn,Kniehl:1998vy,Gambino:1999ai,Freitas:2002ja}.

\subsubsection{Mass renormalization}
\label{sec:mass-renormalization}

The real and imaginary parts of the pole condition in eq.~\eqref{eq:boson-complex-pole} read
\begin{equation}
\re\hSig(s_p)=0,\qquad
\Mbar\,\Gabar=\im\hSig(s_p),
\label{eq:complex-pole-conditions}
\end{equation}
where the first equation fixes the mass counterterm and the second equation fixes the width.
Counting $\Gabar/\Mbar$ as $\mO(\alpha)$, we evaluate these equations by expanding the self-energy about the real point $s=\Mbar^{2}$ in the loop order and simultaneously via the intermediate $\Mbar\Gabar$ to eventually arrive at a perturbative series solely in $\alpha$ truncated up to $\mO(\alpha^{2})$:
\begin{equation}
\hSig(s_{p})=\hSig_{(1)}(\Mbar^{2})+\hSig_{(2)}(\Mbar^{2})
-i\Mbar\,\Gabar_{(1)}\,\hSig^{\prime}_{(1)}(\Mbar^{2})+\mO(\alpha^{3}),
\label{eq:boson-self-energy-pole-expansion}
\end{equation}
with $\Gabar=\Gabar_{(1)}+\Gabar_{(2)}+\mO(\alpha^3)$.
Here and below it is important to distinguish this univariate perturbative expansion from a usual double-series expansion in $\alpha$ and $\Gabar$ where the vanishing limit of $\Gabar$ is treated as formally independent of $\alpha$ and complicated, possibly non-analytic, dependences on $\Gabar$ are generally expected based on the small-mass limit behaviours of loop integrals. 
If all local counterterms are real the imaginary parts of the hatted and unhatted self-energies coincide at real $s$. 
This does not hold, however, for the complex field renormalization option discussed in section~\ref{sec:filed-renormalization}, for which $\im\Sigma_{(n)}$ and $\im\hSig_{(n)}$ in general differ, even though $\im\hSig_{(1)}(\Mbar^{2})=\im\Sigma_{(1)}(\Mbar^{2})$ still holds.

The imaginary part of the pole condition in eq.~\eqref{eq:complex-pole-conditions} then gives
\begin{align}
\Mbar\,\Gabar_{(1)}={}&\im\hSig_{(1)}(\Mbar^{2})=\im\Sigma_{(1)}(\Mbar^{2}),\nn
\Mbar\,\Gabar_{(2)}={}&\im\hSig_{(2)}(\Mbar^{2})-\im\Sigma_{(1)}(\Mbar^{2})\,\re\hSig^{\prime}_{(1)}(\Mbar^{2}).
\label{eq:boson-width-expansion}
\end{align}
For both real-field prescriptions introduced in section~\ref{sec:filed-renormalization}, this condition simplifies according to
\begin{equation}
\re\hSig'_{(1)}(\Mbar^{2})=0
\quad\Longrightarrow\quad
\Mbar\Gabar_{(2)}=\im\Sigma_{(2)}(\Mbar^{2}).
\end{equation}
The real part of the pole condition in eq.~\eqref{eq:complex-pole-conditions} becomes
\begin{align}
0
&=
\re\hSig_{(1)}(\Mbar^{2})
, \nn
0
&=
\re\hSig_{(2)}(\Mbar^{2})+\im\Sigma_{(1)}(\Mbar^{2})\,\im\hSig^{\prime}_{(1)}(\Mbar^{2})
,
\label{eq:boson-pole-condition-expanded}
\end{align}
where the first equation in eq.~\eqref{eq:boson-width-expansion} has been used in the last term; this condition determines the mass counterterm.

The above expansions formally require the self-energies to be analytic or Taylor-expand-able around $\Mbar^{2}$ in a neighbourhood of size $\Mbar\Gabar$. 
For the $W$ boson, this requirement does not seem to be met at first sight, since technically the massless photon leads to the $W\gamma$-threshold at $s=\Mbar_{\PW}^{2}$~\cite{Passera:1998uj,Kniehl:2001ch,Denner:2019vbn}. 
However, with these singularities regularized by a dimensionless regulator $\epsilon$ in DR, the expansions performed in this section (and the subsequent section~\ref{sec:unstable-fermions}) still apply order by order, giving an infrared-finite mass counterterm~\cite{Jegerlehner:2001fb,Freitas:2002ja} and field renormalization constants whose infrared divergences cancel against real-photon emission in inclusive $W$ decay widths.\footnote{In fact, technically similar situations also appear even for stable charged particles, such as massive quarks in QCD, when a renormalized quark mass not coinciding with the real-valued pole mass, \emph{e.g.}~$\MSbar$ mass, is employed from the outset to directly evaluate the QCD amplitudes~\cite{Chen:2026gls}; and the potential (non-analytic) infrared singular behaviour seen in individual pieces regularized with a mass-dimensionful regulator (\emph{e.g.}~off-shellness or width) poses no issue and hence no obstacle in these perturbative mass-transformation expansions with dimensional regularization.}
The photonic and gluonic thresholds of the charged unstable fermions are treated in the same way (section~\ref{sec:unstable-fermions}).

For the Higgs and transverse $W$ components, multiplicative renormalization gives
\begin{equation}
\hSig_{i}(s)
=\Sigma_{i}(s)+(s-\Mbar_{i}^{2})\delta Z_{i}
-\delta \Mbar_{i}^{2}(1+\delta Z_{i}),
\qquad i=\PH,\PW,
\label{eq:boson-local-counterterms}
\end{equation}
where $\Sigma_{i,(2)}$ includes the subloop counterterms discussed in section~\ref{sec:conventions}.
The mass counterterms are
\begin{align}
\delta \Mbar^{2}_{i,(1)}={}&\re\Sigma_{i,(1)}(\Mbar_{i}^{2}),\nn
\delta \Mbar^{2}_{i,(2)}={}&\re\Sigma_{i,(2)}(\Mbar_{i}^{2})-\re\bigl\{\delta Z_{i,(1)}\,\Sigma_{i,(1)}(\Mbar_{i}^{2})\bigr\}
+\im\Sigma_{i,(1)}(\Mbar_{i}^{2})\,\im\Sigma^{\prime}_{i,(1)}(\Mbar_{i}^{2}).
\label{eq:higgs-w-mass-counterterms}
\end{align}
For complex field constants, the next-to-last term in this equation becomes a product of two complex quantities.

The field transformation~\eqref{eq:bare-neutral-fields} generates the local counterterms
\begin{equation}
\hSig^{\TT}_{\PZ\PZ}(s)=\Sigma^{\TT}_{\PZ\PZ}(s)+(s-\Mbar_{\PZ}^{2})\,\delta Z_{\PZ\PZ}-\delta \Mbar^{2}_{\PZ}\,(1+\delta Z_{\PZ\PZ})+\frac{s}{4}\,\big(\delta Z_{\PA\PZ}\big)^{2},
\label{eq:z-local-counterterms}
\end{equation}
which holds to all orders and differs from eq.~\eqref{eq:boson-local-counterterms} by the last term; $\Sigma^{\TT}_{\PZ\PZ,(2)}$ contains the one-loop constants $\delta Z_{\PZ\PZ,(1)}$ and $\delta Z_{\PA\PZ,(1)}$ on its external legs.
The mixing condition in eq.~\eqref{eq:neutral-mixing-conditions} at the real point $s=\Mbar_{\PZ}^{2}$ makes the one-loop transition purely absorptive at this point, $\hSig^{\TT}_{\PA\PZ,(1)}(\Mbar_{\PZ}^{2})=i\,\im\Sigma^{\TT}_{\PA\PZ,(1)}(\Mbar_{\PZ}^{2})$, so that the mixing term $-[\hSig^{\TT}_{\PA\PZ,(1)}(s)]^{2}/s$ of eq.~\eqref{eq:effective-z-self-energy} is real there through $\mO(\alpha^{2})$.
Hence the width and $\delta \Mbar^{2}_{\PZ,(1)}$ follow from eqs.~\eqref{eq:boson-width-expansion} and~\eqref{eq:higgs-w-mass-counterterms} with $\Sigma_{i}\to\Sigma^{\TT}_{\PZ\PZ}$, whereas the two-loop mass counterterm acquires two mixing terms,
\begin{align}
\delta \Mbar^{2}_{\PZ,(2)}={}&\re\Sigma^{\TT}_{\PZ\PZ,(2)}(\Mbar_{\PZ}^{2})-\re\bigl\{\delta Z_{\PZ\PZ,(1)}\,\Sigma^{\TT}_{\PZ\PZ,(1)}(\Mbar_{\PZ}^{2})\bigr\}
+\im\Sigma^{\TT}_{\PZ\PZ,(1)}(\Mbar_{\PZ}^{2})\,\im\Sigma^{\TT\prime}_{\PZ\PZ,(1)}(\Mbar_{\PZ}^{2})\nn
&+\frac{\Mbar_{\PZ}^{2}}{4}\,\big(\delta Z_{\PA\PZ,(1)}\big)^{2}
+\frac{1}{\Mbar_{\PZ}^{2}}\,\big[\im\Sigma^{\TT}_{\PA\PZ,(1)}(\Mbar_{\PZ}^{2})\big]^{2}.
\label{eq:z-mass-counterterm}
\end{align}
This result agrees with ref.~\cite{Freitas:2002ja} for real $\delta Z_{\PZ\PZ}$; the term with $(\delta Z_{\PA\PZ,(1)})^{2}$ stems from the local counterterm~\eqref{eq:z-local-counterterms}, the last term from the mixing term of $\hSig^{\mathrm{eff}}_{\PZ}$.

Expanding the bare counterpart of eq.~\eqref{eq:weak-angle-definition} yields the weak mixing angle constants,
\begin{align}
\frac{\delta c_{\mathrm{W},(1)}}{\cw}
&=\frac{1}{2}\Big(\frac{\delta\Mbar_{\PW,(1)}^{2}}{\Mbar_{\PW}^{2}}-\frac{\delta\Mbar_{\PZ,(1)}^{2}}{\Mbar_{\PZ}^{2}}\Big),
\qquad \delta s_{\mathrm{W},(1)}=-\frac{\cw}{\sw}\delta c_{\mathrm{W},(1)},\nn
\frac{\delta c_{\mathrm{W},(2)}}{\cw}
&=\frac{1}{2}\Big(\frac{\delta\Mbar_{\PW,(2)}^{2}}{\Mbar_{\PW}^{2}}-\frac{\delta\Mbar_{\PZ,(2)}^{2}}{\Mbar_{\PZ}^{2}}\Big)\nn
&\quad-\frac{1}{8}\Big(\frac{\delta\Mbar_{\PW,(1)}^{2}}{\Mbar_{\PW}^{2}}-\frac{\delta\Mbar_{\PZ,(1)}^{2}}{\Mbar_{\PZ}^{2}}\Big)
\Big(\frac{\delta\Mbar_{\PW,(1)}^{2}}{\Mbar_{\PW}^{2}}+3\frac{\delta\Mbar_{\PZ,(1)}^{2}}{\Mbar_{\PZ}^{2}}\Big),\nn
\delta s_{\mathrm{W},(2)}
&=-\frac{\cw}{\sw}\delta c_{\mathrm{W},(2)}
-\frac{\big(\delta c_{\mathrm{W},(1)}\big)^{2}+\big(\delta s_{\mathrm{W},(1)}\big)^{2}}{2\sw}.
\label{eq:weak-angle-counterterms}
\end{align}
The sine counterterms follow from $s_{\mathrm{W},0}^{2}+c_{\mathrm{W},0}^{2}=1$.

\subsubsection{Field renormalization}
\label{sec:filed-renormalization}

The pole conditions~\eqref{eq:complex-pole-conditions} fix the mass and the width but leave the field (re)normalization free.
Since this normalization is a convention for an unstable particle, we consider three prescriptions:~(I) complex field constants with unit residue and~(II) real field constants with the real part of the residue normalized to unity, and alternative~(III) real field constants that normalize the width,
\begin{align}
\text{(I):}\quad&%
R_p=1, &&\text{complex field constants},\nn
\text{(II):}\quad&%
\re R_p=1, &&\text{real field constants},\nn
\text{(III):}\quad&\im\hSig(\Mbar^{2})=\Mbar\,\Gabar, &&\text{real field constants}.
\label{eq:boson-field-prescriptions}
\end{align}
Since $1/R_{p}=1+\hSig^{\prime}(s_{p})$ by eq.~\eqref{eq:boson-pole-residue}, prescription~(I) sets the residue to unity, as in the CMS~\cite{Denner:2005fg,Denner:2019vbn}, whereas prescription (II) fixes only $\re R_p=1$ and thus leaves a non-trivial residue to be incorporated separately.

In prescription~(I), expanding $\hSig^{\prime}(s_{p})=0$ to second perturbative order leads to the following equations for the complex field constants
\begin{align}
\delta Z^{\rm(I)}_{(1)}{}&=-\Sigma^{\prime}_{(1)}(\Mbar^{2}),\nn
\delta Z^{\rm(I)}_{(2)}{}&=-\Sigma^{\prime}_{(2)}(\Mbar^{2})+i\,\im\Sigma_{(1)}(\Mbar^{2})\,\Sigma^{\prime\prime}_{(1)}(\Mbar^{2}).
\label{eq:boson-field-constants-complex}
\end{align}
Prescription~(II) instead imposes only the real part of $R_{p}=1$, which through two loops reads
\begin{equation}
0 = 
\re\hSig^{\prime}_{(1)}(\Mbar^{2}) +
\Big\{\re\hSig^{\prime}_{(2)}(\Mbar^{2})+\im\Sigma_{(1)}(\Mbar^{2})\,\im\Sigma^{\prime\prime}_{(1)}(\Mbar^{2})+\big[\im\Sigma^{\prime}_{(1)}(\Mbar^{2})\big]^{2}\Big\},
\label{eq:real-field-condition-expanded}
\end{equation}
from which the one- and two-loop field renormalization counterterms are found to have the following form
\begin{align}
&\delta Z^{\rm(II)}_{(1)}{}=-\re\Sigma^{\prime}_{(1)}(\Mbar^{2}),\nn
&\delta Z^{\rm(II)}_{(2)}{}=-\re\Sigma^{\prime}_{(2)}(\Mbar^{2})-\im\Sigma_{(1)}(\Mbar^{2})\,\im\Sigma^{\prime\prime}_{(1)}(\Mbar^{2})-\bigl[\im\Sigma^{\prime}_{(1)}(\Mbar^{2})\bigr]^2.
\label{eq:boson-field-constants-real}
\end{align}
Since only the real part of the resiude $R_p$ is fixed to unity in prescription~(II), there remains a non-trivial residue:
\begin{equation}
    R_p = 1+ i\,\im\biggl(\frac{1}{1+\hSig'(s_p)}\biggr),
    \qquad
|R_{p}|=1+\frac{1}{2}\big[\im\Sigma^{\prime}_{(1)}(\Mbar^{2})\big]^{2}+\mO(\alpha^{3}).
\label{eq:residue-boson}
\end{equation}
In a pole-factorized amplitude, the factor $R_{p}^{1/2}$ can be assigned to each of the production and decay factors~\cite{Chen:2022dow}.
Prescription~(I) absorbs these factors into complex field constants, which is equivalent to using the real constants of prescription~(II) together with the explicit factors $R_{p}^{1/2}$.%
\footnote{With complex counterterms, prescription~(I) requires the same complex field constants in all counterterm vertices of the field, including those in subloops.
The field and its conjugate are rescaled by the same factor, without complex conjugation, as in the CMS~\cite{Denner:2005fg,Denner:2019vbn}, which makes the so-renormalized Lagrangian not Hermitian. %
Unlike in the CMS, the masses $\Mbar$, the mass counterterms and the couplings remain real, so that the Feynman rules change only in the field-constant terms of the counterterms and no spurious imaginary parts arise from complex masses and couplings, which in the CMS violate the cutting relations at higher orders~\cite{Denner:2014zga}.}

Prescription~(III) chooses to normalize the field such that the absorptive part of the self-energy at the real renormalized mass point equals $\Mbar\Gabar$, with the width $\Gabar$ defined in eq.~\eqref{eq:complex-pole-conditions}~\cite{Kniehl:2000kk,Nekrasov:2001nh,Kniehl:2001ch}, rather than normalizing the residue at the complex pole, and is implicit in the NNLO partial widths obtained from the imaginary part of the pole~\cite{Freitas:2014hra,Chen:2020xzx}.
It follows from expanding the self-energy function in the second pole-width equation in~\eqref{eq:complex-pole-conditions} around $s = \Mbar^{2}$: 
\begin{equation}
\Mbar\Gabar=\im\hSig(\Mbar^{2})-\Mbar\Gabar\,\re\hSig^{\prime}(\Mbar^{2})-\frac{(\Mbar\Gabar)^{2}}{2}\,\im\hSig^{\prime\prime}(\Mbar^{2})+\mO(\alpha^{4}).
\label{eq:width-versus-residue}
\end{equation}
Imposing the defining condition $\Mbar\Gabar=\im\hSig(\Mbar^{2})$ of prescription~(III) leads, up to two loops, to 
$$\re\hSig^{\prime}(\Mbar^{2})=-\frac{1}{2}\Mbar\Gabar\,\im\hSig^{\prime\prime}(\Mbar^{2})+\mO(\alpha^{3})\,,
$$ 
which results in, more explicitly,  
\begin{align}
\delta Z^{\rm{(III)}}_{(1)}{}&=-\re\Sigma^{\prime}_{(1)}(\Mbar^{2}),\nn
\delta Z^{\rm{(III)}}_{(2)}{}&=-\re\Sigma^{\prime}_{(2)}(\Mbar^{2})-\frac{1}{2}\,\im\Sigma_{(1)}(\Mbar^{2})\,\im\Sigma^{\prime\prime}_{(1)}(\Mbar^{2}).
\label{eq:boson-field-constants-width}
\end{align}

All three prescriptions specified above give the same mass counterterm and width, but their field (re)normalization constants differ, albeit only by finite factors stemming from the imaginary part of the self-energy function.
Given that the field renormalization of an unstable particle does not have a physical interpretation in terms of asymptotic states, the choice between eqs.~\eqref{eq:boson-field-constants-complex}, \eqref{eq:boson-field-constants-real}, and~\eqref{eq:boson-field-constants-width} is simply a consideration of technical convenience for complete resonant amplitudes and for partial widths defined at the complex pole. %
For the $Z$ boson, the prescriptions are imposed on $\hSig^{\mathrm{eff}}_{\PZ}$, so that $\delta Z_{\PZ\PZ,(2)}$ receives additional terms from $(\delta Z_{\PA\PZ,(1)})^{2}$ and from the mixing term.
In particular, eq.~\eqref{eq:boson-field-constants-real} in prescription~(II) holds with $\hSig\to\hSig^{\mathrm{eff}}_{\PZ}$: the mixing term of eq.~\eqref{eq:effective-z-self-energy} contributes to $\im\hSig^{\mathrm{eff}\,\prime}_{\PZ}(s_{p})$ from two loops on and therefore changes $|R^{\PZ}_p|$ only at $\mO(\alpha^{3})$.

\subsection{Renormalization for unstable fermions}
\label{sec:unstable-fermions}

The top-quark propagator is given by eq.~\eqref{eq:fermion-propagator} with $\Pf=\Pt$ and $m_{\Pf}=m_{\Pt}$, and the local counterterms are given by eq.~\eqref{eq:fermion-local-counterterms}.
The complex pole defines its mass and width by
\begin{equation}
D_{\Pt}(\mu_{\Pt}^{2})=0,\qquad
\mu_{\Pt}=m_{\Pt}-\frac{i}{2}\Gamma_{\Pt},\qquad
\mu_{\Pt}^{2}=m_{\Pt}^{2}-i\,m_{\Pt}\Gamma_{\Pt}-\frac{\Gamma_{\Pt}^{2}}{4},
\label{eq:top-pole-def}
\end{equation}
where $m_{\Pt}\equiv\re\mu_{\Pt}$ is the usual pole mass and $\Gamma_{\Pt}$ the width of the top quark.\footnote{The bosonic parametrization of the same pole, $\mu_{\Pt}^{2}=\Mbar_{\Pt}^{2}-i\Mbar_{\Pt}\Gabar_{\Pt}$, gives $m_{\Pt}-\Mbar_{\Pt}=\Gamma_{\Pt}^{2}/(8m_{\Pt})+\mO(\Gamma_{\Pt}^{4}/m_{\Pt}^{3})$, formally of $\mO(\alpha^{2})$, which has to be taken into account when top-quark results are combined with pole parameters defined through $s_{p}$.}

\subsubsection{Mass renormalization}
\label{sec:top-mass-renormalization}

Eq.~\eqref{eq:top-pole-def} implies the following two pole conditions
\begin{align}
\re D_{\Pt}(\mu_{\Pt}^2)=0,
\qquad
\im D_{\Pt}(\mu_{\Pt}^2)=0,
\label{eq:top-pole-condition}
\end{align}
which fix the mass counterterm and determine the width.
Counting $\Gamma_{\Pt}/m_{\Pt}$ as $\mO(\alpha)$, we expand the self-energies about the real point $p^{2}=m_{\Pt}^{2}$ in the loop order and simultaneously in $\Gamma_{\Pt}/m_{\Pt}$ (taken as an intermediate function to be further expanded in $\alpha$ as commented below \eqref{eq:boson-self-energy-pole-expansion}),
\begin{equation}
\Sigma^{X}_{\Pt}(\mu_{\Pt}^{2})=\Sigma^{X}_{\Pt,(1)}(m_{\Pt}^{2})+\Sigma^{X}_{\Pt,(2)}(m_{\Pt}^{2})
-i\,m_{\Pt}\Gamma_{\Pt,(1)}\Sigma^{X\prime}_{\Pt,(1)}(m_{\Pt}^{2})+\mO(\alpha^{3}),
\qquad X=\LL,\RR,{\rm S}.
\label{eq:top-se-real-point}
\end{equation}
Order by order, these pole conditions give
\begin{equation}
\delta m_{\Pt,(1)}=\frac{m_{\Pt}}{2}\re\Sigma^{M}_{\Pt,(1)}(m_{\Pt}^{2}),\qquad
\Gamma_{\Pt,(1)}=m_{\Pt}\,\im\Sigma^{M}_{\Pt,(1)}(m_{\Pt}^{2}),
\label{eq:top-mass-width-one-loop}
\end{equation}
with $\Sigma^M$ defined in eq.~\eqref{eq:sigmaM}, and the two-loop mass counterterm and width
\begin{align}
\delta m_{\Pt,(2)}={}&
\frac{m_{\Pt}}{2}\,\re\Sigma^{M}_{\Pt,(2)}(m_{\Pt}^{2})
-\frac{\delta m_{\Pt,(1)}}{2}\,\re\big(\delta Z^{\LL}_{\Pt,(1)}+\delta Z^{\RR}_{\Pt,(1)}\big)
\nn
&+\frac{m_{\Pt}}{8}\,\re\Big[\big(\delta Z^{\LL}_{\Pt,(1)}-\delta Z^{\RR}_{\Pt,(1)}\big)^{2}\Big]
-\frac{m_{\Pt}}{8}\,\re\Big[\big(\hSig^{\LL}_{\Pt,(1)}(m_{\Pt}^{2})-\hSig^{\RR}_{\Pt,(1)}(m_{\Pt}^{2})\big)^{2}\Big]
\nn
&+\frac{m_{\Pt}}{4}\,\im\Sigma^{M}_{\Pt,(1)}(m_{\Pt}^{2})\,\im\Big[\hSig^{\LL}_{\Pt,(1)}(m_{\Pt}^{2})+\hSig^{\RR}_{\Pt,(1)}(m_{\Pt}^{2})+2m_{\Pt}^{2}\,\Sigma^{M\prime}_{\Pt,(1)}(m_{\Pt}^{2})\Big],
\nn
\Gamma_{\Pt,(2)}={}&
m_{\Pt}\,\im\Sigma^{M}_{\Pt,(2)}(m_{\Pt}^{2})
-\delta m_{\Pt,(1)}\,\im\big(\delta Z^{\LL}_{\Pt,(1)}+\delta Z^{\RR}_{\Pt,(1)}\big)
\nn
&+\frac{m_{\Pt}}{4}\,\im\Big[\big(\delta Z^{\LL}_{\Pt,(1)}-\delta Z^{\RR}_{\Pt,(1)}\big)^{2}\Big]
-\frac{m_{\Pt}}{4}\,\im\Big[\big(\hSig^{\LL}_{\Pt,(1)}(m_{\Pt}^{2})-\hSig^{\RR}_{\Pt,(1)}(m_{\Pt}^{2})\big)^{2}\Big]
\nn
&-\frac{m_{\Pt}}{2}\,\im\Sigma^{M}_{\Pt,(1)}(m_{\Pt}^{2})\,\re\Big[\hSig^{\LL}_{\Pt,(1)}(m_{\Pt}^{2})+\hSig^{\RR}_{\Pt,(1)}(m_{\Pt}^{2})+2m_{\Pt}^{2}\,\Sigma^{M\prime}_{\Pt,(1)}(m_{\Pt}^{2})\Big],
\label{eq:top-mass-two-loop}
\end{align}
where the one-loop relation for $\Gamma_{\Pt,(1)}$ in eq.~\eqref{eq:top-mass-width-one-loop} has been used.
For a stable fermion without absorptive parts the one-loop field conditions imply $\hSig^{\LL}_{f,(1)}(m_f^2)=\hSig^{\RR}_{f,(1)}(m_f^2)$, and eq.~\eqref{eq:top-mass-two-loop} reduces to the mass counterterm in eq.~\eqref{eq:fermion-two-loop-constants}.

\subsubsection{Field renormalization}
\label{sec:top-filed-renormalization}

In analogy with the stable fermions, we further demand the following expanded form of the full renormalized propagator
\begin{equation}
G_{\Pt}(p)=i\,\frac{\slp+\mu_{\Pt}}{p^{2}-\mu_{\Pt}^{2}}+\text{terms regular at }p^{2}=\mu_{\Pt}^{2},
\label{eq:top-residue-demand}
\end{equation}
\emph{i.e.} that the residue of the pole has its tree-level form, which implies
\begin{equation}
\frac{N_{\Pt}(p)}{D^{\prime}_{\Pt}(p^{2})}\bigg|_{p^{2}=\mu_{\Pt}^{2}}=\slp+\mu_{\Pt}.
\label{eq:top-residue-cond}
\end{equation}
In terms of the chiral and scalar coefficients, this residue condition can be decomposed as 
\begin{equation}
R_{\LL}\equiv\frac{1+\hSig^{\RR}_{\Pt}(\mu_{\Pt}^{2})}{D^{\prime}_{\Pt}(\mu_{\Pt}^{2})}=1,
\qquad
R_{\RR}\equiv\frac{1+\hSig^{\LL}_{\Pt}(\mu_{\Pt}^{2})}{D^{\prime}_{\Pt}(\mu_{\Pt}^{2})}=1,
\qquad
R_{S}\equiv\frac{m_{\Pt}\big[1-\hSig^{S}_{\Pt}(\mu_{\Pt}^{2})\big]}{\mu_{\Pt}D^{\prime}_{\Pt}(\mu_{\Pt}^{2})}=1,
\label{eq:top-residue-kinetic}
\end{equation}
where the index labels the propagating chirality: $P_{\LL}G_{\Pt}P_{\RR}$ has residue $iR_{\LL}\slp P_{\RR}$.
As for stable fermions, the scalar coefficient follows from the pole condition in eq.~\eqref{eq:top-pole-condition}: on the branch connected to the tree level, $m_{\Pt}(1-\hSig^{S}_{\Pt})=\mu_{\Pt}\sqrt{(1+\hSig^{\LL}_{\Pt})(1+\hSig^{\RR}_{\Pt})}$ at $p^{2}=\mu_{\Pt}^{2}$, so that $R_{\mS}=\sqrt{R_{\LL}R_{\RR}}$ to all orders and the scalar coefficient supplies no additional normalization constraint.

Expanding the two independent conditions in eq.~\eqref{eq:top-residue-kinetic} in perturbation theory with $\Gamma_{\Pt}/m_{\Pt}=\mO(\alpha)$ yields at first order
\begin{equation}
0=R_{\LL/\RR,(1)}\equiv
-\hSig^{\LL/\RR}_{\Pt,(1)}(m_{\Pt}^{2})
-m_{\Pt}^{2}\,\Sigma^{M\prime}_{\Pt,(1)}(m_{\Pt}^{2}),
\label{eq:residue-condition-exp1}
\end{equation}
and at second order
\begin{align}
\label{eq:residue-condition-exp2}
0
=&\,R_{\LL/\RR,(2)} \equiv \nn
&-\hSig^{\LL/\RR}_{\Pt,(2)}(m_{\Pt}^{2})
-m_{\Pt}^{2}\,\Sigma^{M\prime}_{\Pt,(2)}(m_{\Pt}^{2})
+\big[\hSig^{\LL/\RR}_{\Pt,(1)}(m_{\Pt}^{2})+m_{\Pt}^{2}\,\Sigma^{M\prime}_{\Pt,(1)}(m_{\Pt}^{2})\big]^{2}
\nn
&+\frac{m_{\Pt}^{2}}{2}\big[\hSig^{\LL/\RR}_{\Pt,(1)}(m_{\Pt}^{2})-\hSig^{\RR/\LL}_{\Pt,(1)}(m_{\Pt}^{2})\big]\big[\Sigma^{\LL/\RR\,\prime}_{\Pt,(1)}(m_{\Pt}^{2})-\Sigma^{\RR/\LL\,\prime}_{\Pt,(1)}(m_{\Pt}^{2})-\Sigma^{M\prime}_{\Pt,(1)}(m_{\Pt}^{2})\big]
\\ 
&+i\,m_{\Pt}^{2}\,\im\Sigma^{M}_{\Pt,(1)}(m_{\Pt}^{2})
\Big[\frac{3}{2}\Sigma^{\LL/\RR\,\prime}_{\Pt,(1)}(m_{\Pt}^{2})+\frac{1}{2}\Sigma^{\RR/\LL\,\prime}_{\Pt,(1)}(m_{\Pt}^{2})
+\frac{1}{2}\Sigma^{M\prime}_{\Pt,(1)}(m_{\Pt}^{2})+m_{\Pt}^{2}\,\Sigma^{M\prime\prime}_{\Pt,(1)}(m_{\Pt}^{2})\Big],
\nonumber
\end{align}
where %
the terms proportional to $\im\Sigma^{M}_{\Pt,(1)}=\Gamma_{\Pt,(1)}/m_\Pt$ stem from the imaginary part of $\mu_\Pt^2$.
These conditions are complex and cannot, in general, be satisfied with real field constants~\cite{Kniehl:2008cj}.
We therefore distinguish two different prescriptions: 
(I) complex field constants with unit residue and~(II) real field constants with the real part of the residue normalized to unity,
\begin{align}
\text{(I):}\quad& R_{\LL}=R_{\RR}=1,           &&\text{complex field constants},\nn
\text{(II):}\quad&\re R_{\LL}= \re R_{\RR}=1,  &&\text{real field constants}.
\label{eq:fermion-field-prescriptions}
\end{align}

\paragraph{Prescription (I): complex field constants.}
With complex $\delta Z^{\LL}_\Pt$ and $\delta Z^{\RR}_\Pt$, eq.~\eqref{eq:residue-condition-exp1} gives
\begin{equation}
\delta Z^{\LL/\RR,(\mathrm{I})}_{\Pt,(1)}=-\Sigma^{\LL/\RR}_{\Pt,(1)}(m_{\Pt}^{2})-m_{\Pt}^{2}\,\Sigma^{M\prime}_{\Pt,(1)}(m_{\Pt}^{2}),
\label{eq:top-field-complex-1}
\end{equation}
so that $\hSig^{\LL}_{\Pt,(1)}(m_{\Pt}^{2})=\hSig^{\RR}_{\Pt,(1)}(m_{\Pt}^{2})=-m_{\Pt}^{2}\Sigma^{M\prime}_{\Pt,(1)}(m_{\Pt}^{2})$. 
The chiral-difference squares $\big(\hSig^{\LL}_{\Pt,(1)}(m_{\Pt}^{2})-\hSig^{\RR}_{\Pt,(1)}(m_{\Pt}^{2})\big)^{2}$ and the absorptive products in eq.~\eqref{eq:top-mass-two-loop} vanish.
Therefore, the resulting expressions for $\delta m_{\Pt,(2)}$ and $\Gamma_{\Pt,(2)}$ are simplified as: %
\begin{align}
\delta m_{\Pt,(2)}={}&\frac{m_{\Pt}}{2}\,\re\Sigma^{M}_{\Pt,(2)}(m_{\Pt}^{2})
\nn
&+\frac{m_{\Pt}}{4}\,\re\Sigma^{M}_{\Pt,(1)}(m_{\Pt}^{2})\,\re\Big[\Sigma^{\LL}_{\Pt,(1)}(m_{\Pt}^{2})+\Sigma^{\RR}_{\Pt,(1)}(m_{\Pt}^{2})+2m_{\Pt}^{2}\,\Sigma^{M\prime}_{\Pt,(1)}(m_{\Pt}^{2})\Big]
\nn
&+\frac{m_{\Pt}}{8}\,\re\Big[\big(\Sigma^{\LL}_{\Pt,(1)}(m_{\Pt}^{2})-\Sigma^{\RR}_{\Pt,(1)}(m_{\Pt}^{2})\big)^{2}\Big],
\nn
\Gamma_{\Pt,(2)}={}&m_{\Pt}\,\im\Sigma^{M}_{\Pt,(2)}(m_{\Pt}^{2})
\nn
&+\frac{m_{\Pt}}{2}\,\re\Sigma^{M}_{\Pt,(1)}(m_{\Pt}^{2})\,\im\Big[\Sigma^{\LL}_{\Pt,(1)}(m_{\Pt}^{2})+\Sigma^{\RR}_{\Pt,(1)}(m_{\Pt}^{2})+2m_{\Pt}^{2}\,\Sigma^{M\prime}_{\Pt,(1)}(m_{\Pt}^{2})\Big]
\nn
&+\frac{m_{\Pt}}{2}\,\re\big(\Sigma^{\LL}_{\Pt,(1)}(m_{\Pt}^{2})-\Sigma^{\RR}_{\Pt,(1)}(m_{\Pt}^{2})\big)\,\im\big(\Sigma^{\LL}_{\Pt,(1)}(m_{\Pt}^{2})-\Sigma^{\RR}_{\Pt,(1)}(m_{\Pt}^{2})\big).
\label{eq:top-mass-complex-2}
\end{align}
At second order, one obtains for the complex field constants
\begin{align}
\label{eq:top-field-complex-2}
\delta Z^{\LL/\RR,(\mathrm{I})}_{\Pt,(2)}={}&
-\Sigma^{\LL/\RR}_{\Pt,(2)}(m_{\Pt}^{2})-m_{\Pt}^{2}\Sigma^{M\prime}_{\Pt,(2)}(m_{\Pt}^{2})\\ 
&+im_{\Pt}^{2}\,\im\Sigma^{M}_{\Pt,(1)}(m_{\Pt}^{2})
\Big[\frac{3}{2}\Sigma^{\LL/\RR\,\prime}_{\Pt,(1)}(m_{\Pt}^{2})+\frac{1}{2}\Sigma^{\RR/\LL\,\prime}_{\Pt,(1)}(m_{\Pt}^{2})+\frac{1}{2}\Sigma^{M\prime}_{\Pt,(1)}(m_{\Pt}^{2})+m_{\Pt}^{2}\Sigma^{M\prime\prime}_{\Pt,(1)}(m_{\Pt}^{2})\Big].
\nonumber
\end{align}
As in the CMS, the complex constants are introduced at the amplitude level, with the same factors for spinors and adjoint spinors~\cite{Espriu:2002xv,Bharucha:2012nx,Denner:2019vbn}, so that Hermitian counterterm Feynman rules, such as those of the \textsc{FeynArts} model file \texttt{SM.mod}~\cite{Hahn:2000kx}, have to be adapted.

\paragraph{Prescription (II): real field constants.}
With real field constants, we impose $\re R_{\LL}=\re R_{\RR}=1$ and retain the absorptive residue explicitly.
Taking the real parts of eqs.~\eqref{eq:residue-condition-exp1} and~\eqref{eq:residue-condition-exp2} gives
\begin{align}
\label{eq:top-real-constants}
\delta Z^{\LL/\RR,(\mathrm{II})}_{\Pt,(1)}={}
&-\re\Big[\Sigma^{\LL/\RR}_{\Pt,(1)}(m_{\Pt}^{2})+m_{\Pt}^{2}\,\Sigma^{M\prime}_{\Pt,(1)}(m_{\Pt}^{2})\Big], \displaybreak[0]
\\
\delta Z^{\LL/\RR,(\mathrm{II})}_{\Pt,(2)}={}
&-\re\Big[\Sigma^{\LL/\RR}_{\Pt,(2)}(m_{\Pt}^{2})+m_{\Pt}^{2}\,\Sigma^{M\prime}_{\Pt,(2)}(m_{\Pt}^{2})\Big]-\Big(\im\Big[\Sigma^{\LL/\RR}_{\Pt,(1)}(m_{\Pt}^{2})+m_{\Pt}^{2}\,\Sigma^{M\prime}_{\Pt,(1)}(m_{\Pt}^{2})\Big]\Big)^{2}
\nn
&-\frac{m_{\Pt}^{2}}{2}\,\im\Big[\Sigma^{\LL/\RR}_{\Pt,(1)}(m_{\Pt}^{2})-\Sigma^{\RR/\LL}_{\Pt,(1)}(m_{\Pt}^{2})\Big]
\im\Big[\Sigma^{\LL/\RR\,\prime}_{\Pt,(1)}(m_{\Pt}^{2})-\Sigma^{\RR/\LL\,\prime}_{\Pt,(1)}(m_{\Pt}^{2})-\Sigma^{M\prime}_{\Pt,(1)}(m_{\Pt}^{2})\Big]
\nn
&-m_{\Pt}^{2}\,\im\Sigma^{M}_{\Pt,(1)}(m_{\Pt}^{2})\,\im\Big[
\begin{aligned}[t] &\frac{3}{2}\Sigma^{\LL/\RR\,\prime}_{\Pt,(1)}(m_{\Pt}^{2})+\frac{1}{2}\Sigma^{\RR/\LL\,\prime}_{\Pt,(1)}(m_{\Pt}^{2}) \nn
&+\frac{1}{2}\Sigma^{M\prime}_{\Pt,(1)}(m_{\Pt}^{2})+m_{\Pt}^{2}\,\Sigma^{M\prime\prime}_{\Pt,(1)}(m_{\Pt}^{2})\Big].
\end{aligned}
\nonumber
\end{align}
With these constants, $\hSig^{\LL/\RR}_{\Pt,(1)}(m_{\Pt}^{2})+m_{\Pt}^{2}\Sigma^{M\prime}_{\Pt,(1)}(m_{\Pt}^{2})=i\,q_{\LL/\RR}$ is purely imaginary, with $q_{\LL/\RR}\equiv\im[\Sigma^{\LL/\RR}_{\Pt,(1)}(m_{\Pt}^{2})+m_{\Pt}^{2}\Sigma^{M\prime}_{\Pt,(1)}(m_{\Pt}^{2})]$, and the mass counterterm and width in eq.~\eqref{eq:top-mass-two-loop} then become
\begin{align}
\delta m_{\Pt,(2)}={}&
\frac{m_{\Pt}}{2}\,\re\Sigma^{M}_{\Pt,(2)}(m_{\Pt}^{2})+\frac{m_{\Pt}}{8}\,\big|\Sigma^{\LL}_{\Pt,(1)}(m_{\Pt}^{2})-\Sigma^{\RR}_{\Pt,(1)}(m_{\Pt}^{2})\big|^{2}
\nn
&+\frac{m_{\Pt}}{4}\,\re\Sigma^{M}_{\Pt,(1)}(m_{\Pt}^{2})\,\re\Big[\Sigma^{\LL}_{\Pt,(1)}(m_{\Pt}^{2})+\Sigma^{\RR}_{\Pt,(1)}(m_{\Pt}^{2})+2m_{\Pt}^{2}\,\Sigma^{M\prime}_{\Pt,(1)}(m_{\Pt}^{2})\Big]
\nn
&+\frac{m_{\Pt}}{4}\,\im\Sigma^{M}_{\Pt,(1)}(m_{\Pt}^{2})\,\im\Big[\Sigma^{\LL}_{\Pt,(1)}(m_{\Pt}^{2})+\Sigma^{\RR}_{\Pt,(1)}(m_{\Pt}^{2})+2m_{\Pt}^{2}\,\Sigma^{M\prime}_{\Pt,(1)}(m_{\Pt}^{2})\Big],
\nn
\Gamma_{\Pt,(2)}={}&m_{\Pt}\,\im\Sigma^{M}_{\Pt,(2)}(m_{\Pt}^{2}).
\label{eq:top-mass-real}
\end{align}
The second term of $\delta m_{\Pt,(2)}$ combines the local product $\frac{m_{\Pt}}{8}(\delta Z^{\LL}_{\Pt,(1)}-\delta Z^{\RR}_{\Pt,(1)})^{2}$ with the chiral-difference square of eq.~\eqref{eq:top-mass-two-loop}, and the width takes the same form as for the bosons with real field constants in section~\ref{sec:mass-renormalization}.

The two prescriptions are related by a complex rescaling of the renormalized top-quark field, $Z^{\LL/\RR,(\mathrm{I})}_{\Pt}=Z^{\LL/\RR,(\mathrm{II})}_{\Pt}\,R^{(\mathrm{II})}_{\LL/\RR}$. %
Since $Z^{\LL/\RR,(\mathrm{II})}_{\Pt}$ is real and $\re R^{(\mathrm{II})}_{\LL/\RR}=1$, the real constants are the real parts of the complex ones, $Z^{\LL/\RR,(\mathrm{II})}_{\Pt}=\re Z^{\LL/\RR,(\mathrm{I})}_{\Pt}$, to all orders and for the same boson field constants.
In the two-loop formulas, this relation and the equality of $\delta m_{\Pt,(2)}$ and $\Gamma_{\Pt,(2)}$ in eqs.~\eqref{eq:top-mass-complex-2} and~\eqref{eq:top-mass-real} require that each prescription be evaluated with its own $\Sigma_{\Pt,(2)}$, in which the one-loop field constants of the two external top lines differ by $\delta Z^{\LL/\RR,(\mathrm{I})}_{\Pt,(1)}-\delta Z^{\LL/\RR,(\mathrm{II})}_{\Pt,(1)}=-i\,q_{\LL/\RR}$.

For prescription II, the residues then deviate from their tree-level form by chirality-dependent imaginary parts.
The kinetic residues are $R_{\LL/\RR}=1-i\,q_{\LL/\RR}-i\,t_{\LL/\RR}+\mO(\alpha^{3})$, with real parts equal to unity, one-loop absorptive terms 
\begin{align}
q_{\LL/\RR} = 
\im \big[\Sigma_{\Pt,(1)}^{\LL/\RR}(m_{\Pt}^2)
+m_{\Pt}^2\Sigma_{\Pt,(1)}^{M\prime}(m_{\Pt}^2)
\big],
\end{align} 
and the two-loop absorptive terms
\begin{align}
t_{\LL/\RR}={}&
\im\big[\Sigma^{\LL/\RR}_{\Pt,(2)}(m_{\Pt}^{2})+m_{\Pt}^{2}\Sigma^{M\prime}_{\Pt,(2)}(m_{\Pt}^{2})\big]
\nn
&
-2m_{\Pt}^{2}\,\im\Sigma^{M}_{\Pt,(1)}(m_{\Pt}^{2})\,\re\Sigma^{\LL/\RR\,\prime}_{\Pt,(1)}(m_{\Pt}^{2})
-m_{\Pt}^{4}\,\im\Sigma^{M}_{\Pt,(1)}(m_{\Pt}^{2})\,\re\Sigma^{M\prime\prime}_{\Pt,(1)}(m_{\Pt}^{2})
\nn
&-2m_{\Pt}^{2}\,\im\big[\Sigma^{\RR/\LL}_{\Pt,(1)}(m_{\Pt}^{2})+\Sigma^{S}_{\Pt,(1)}(m_{\Pt}^{2})\big]\,\re\big[\Sigma^{\RR/\LL\,\prime}_{\Pt,(1)}(m_{\Pt}^{2})+\Sigma^{S\prime}_{\Pt,(1)}(m_{\Pt}^{2})\big],
\label{eq:top-t-absorptive}
\end{align}
which follow from $t_{\LL/\RR}=-\im R_{\LL/\RR,(2)}$ with eq.~\eqref{eq:residue-condition-exp2} and the constants in eq.~\eqref{eq:top-real-constants}.
The residue matrix $\mathcal R_{\Pt}=N_{\Pt}/D'_{\Pt}$ at $p^2=\mu_{\Pt}^2$ is
\begin{align}
\mathcal{R}_{\Pt}(p)={}&\slp\Big[\PR\big(1-iq_{\LL}-it_{\LL}\big)+\PL\big(1-iq_{\RR}-it_{\RR}\big)\Big]
\nn
&+\mu_{\Pt}\Big[1-\frac{i}{2}\big(q_{\LL}+q_{\RR}\big)-\frac{i}{2}\big(t_{\LL}+t_{\RR}\big)+\frac{1}{8}\big(q_{\LL}-q_{\RR}\big)^2\Big]+\mO(\alpha^{3}).
\label{eq:top-onresonance}
\end{align}
Although the real parts of $R_{\LL}$ and $R_{\RR}$ are unity, the scalar residue has $\re R_{\mS}=\re\sqrt{R_{\LL}R_{\RR}}=1+(q_{\LL}-q_{\RR})^2/8+\mO(\alpha^3)$, so that it cannot be normalized together with the kinetic ones unless $q_\LL=q_\RR$.
For a parity-symmetric self-energy, $\Sigma^{\LL}_{\Pt}(p^{2})=\Sigma^{\RR}_{\Pt}(p^{2})$, one has $R_{\LL}=R_{\RR}\equiv r$ and $\mathcal{R}_{\Pt}(p)=r\,(\slp+\mu_{\Pt})$, the fermionic counterpart of the bosonic residue $R_{p}$.

The pole part of the propagator factorizes exactly as
\begin{equation}
G_{\Pt}(p)\big|_{\mathrm{pole}}=i\,F\,\frac{\slp+\mu_{\Pt}}{p^{2}-\mu_{\Pt}^{2}}\,\bar{F},
\qquad
F=\PL\sqrt{R_{\LL}}+\PR\sqrt{R_{\RR}},
\qquad
\bar{F}=\PL\sqrt{R_{\RR}}+\PR\sqrt{R_{\LL}}.
\label{eq:top-complex-factorization}
\end{equation}
An external top quark, understood as the resonant part of a pole-expanded production and decay amplitude, requires these factors in prescription~(II): $F$ multiplies the spinor $u$ of an incoming and $\bar{F}$ the spinor $\bar{u}$ of an outgoing top quark, 
while $F=\bar{F}=1$ in prescription~(I).
For cross-section calculations at NNLO, only the one-loop parts of $R_{\LL/\RR}$ contribute.

\section{Electric charge renormalization and input-parameter schemes}
\label{sec:charge}

The OS electric charge is fixed via the Thomson limit of the electromagnetic vertex.
In this section, we review the results for its two-loop OS counterterm, specify the treatment of light-fermion vacuum polarization and relate the electroweak input schemes and the $\MSbar$ coupling.

\subsection{On-shell charge renormalization and input schemes}
\label{sec:charge_ren}

In the OS scheme, the renormalized charge is defined by the coupling of a zero-momentum photon to an on-shell charged particle, including its external-field normalization, the Thomson limit.
For the scattering of an electron in this limit, in our vertex convention, one has  
\begin{equation}
\bar u(p)\,\hGa^{ee\gamma}_\mu(p,p)\,u(p)\Big|_{p^2=m_e^2}
=ie\,\bar u(p)\gamma_\mu u(p),
\qquad \aze=\frac{e^2}{4\pi}.
\label{eq:thomson}
\end{equation}
Using the QED Ward–Takahashi identity and charge universality yields the all-order relation~\cite{Dittmaier:2021loa}
\begin{equation}
Z_{e}\Big[\sqrt{1+\delta Z_{\PA\PA}}
+\frac{\sw+\delta s_{\mathrm{W}}}{\cw+\delta c_{\mathrm{W}}}\frac{\delta Z_{\PZ A}}{2}\Big]=1,
\qquad e_{0}=Z_{e}e.
\label{eq:charge-ward-all-orders}
\end{equation}
Expanding eq.~\eqref{eq:charge-ward-all-orders} yields the charge counterterms through two loops \cite{Freitas:2002ja}:
\begin{align}
\label{eq:charge-ct-two-loop}
\delta Z_{e,(1)}
&=-\frac{1}{2}\delta Z_{\PA\PA,(1)}-\frac{\sw}{2\cw}\delta Z_{\PZ\PA,(1)}
=\frac{1}{2}\Pi_{(1)}(0)
-\frac{\sw}{\cw}\frac{\Sigma^{\TT}_{\PA\PZ,(1)}(0)}{M_{\PZ}^{2}},
\\
\delta Z_{e,(2)}
&=-\frac{1}{2}\delta Z_{\PA\PA,(2)}-\frac{\sw}{2\cw}\delta Z_{\PZ\PA,(2)}
+\big(\delta Z_{e,(1)}\big)^{2}+\frac{1}{8}\big(\delta Z_{\PA\PA,(1)}\big)^{2}
-\frac{\delta Z_{\PZ\PA,(1)}\delta s_{\mathrm{W},(1)}}{2\cw^{3}}.
\nonumber
\end{align}
Here $\delta Z_{\PA\PA,(2)}$ and $\delta Z_{\PZ\PA,(2)}$ are given in eq.~\eqref{eq:neutral-two-loop-constants}, and $\Pi(s)\equiv\big[\Sigma^{\TT}_{\PA\PA}(s)-\Sigma^{\TT}_{\PA\PA}(0)\big]/s$ is the photon vacuum polarization, whose value at zero momentum,\footnote{In a conventional $R_{\xi}$ gauge, the diagonal photon self-energy alone need not vanish at zero momentum beyond one loop, so its field counterterm must be obtained from $\Sigma^{\TT\prime}_{\PA\PA}(0)$ rather than an unqualified limit of $\Sigma^{\TT}_{\PA\PA}(s)/s$~\cite{Dittmaier:2021loa}.} $\Pi(0)=\Sigma^{\TT\prime}_{\PA\PA}(0)$, enters the charge counterterms at every order through $\delta Z_{\PA\PA}$.
It consists of two parts, $\Pi(s)=\Pi_{\mathrm{light}}(s)+\Pi_{\mathrm{heavy}}(s)$, where $\Pi_{\mathrm{light}}(s)$ comprises the closed loops of the charged leptons and the five light quarks with their QED and QCD corrections, and $\Pi_{\mathrm{heavy}}$ the remainder, which involves the top quark or the $W$, $Z$ and Higgs bosons and can be computed in perturbation theory.

Given that $\Pi_{\mathrm{light}}(0)$ at zero momentum contains non-perturbative QCD effects, it is customary to split it according to
\begin{align}
\Pi_{\mathrm{light}}(0)
&=
\Big(
\Pi_{\mathrm{light}}(0)
-\re\Pi_{\mathrm{light}}(M_{\PZ}^{2})
\Big)
+\re\Pi_{\mathrm{light}}(M_{\PZ}^{2}) \nn
& \equiv
\Delta\alpha(M_{\PZ}^{2}) 
+ \re\Pi_{\mathrm{light}}(M_{\PZ}^{2}),
\label{eq:non-pert-Pi0}
\end{align}
where $\Delta\alpha(M_{\PZ}^{2})$ denotes a UV-finite shift that absorbs the dominant contribution to the difference between the electromagnetic vertex at $q^2=0$ and at $q^2 =M_\PZ^2$ (see \emph{e.g.} \cite{Denner:2019vbn}). 
It can be further decomposed into leptonic and hadronic parts, $\Delta\alpha(M_{\PZ}^{2}) =\Delta\alpha_{\mathrm{lep}}(M_{\PZ}^{2})+\Delta\alpha_{\mathrm{had}}^{(5)}(M_{\PZ}^{2})$, where the former is known perturbatively through four loops~\cite{Kallen:1955fb,Steinhauser:1998rq,Sturm:2013uka}, and the non-perturbative hadronic part is extracted from $e^{+}e^{-}\to\mathrm{hadrons}$ data through a dispersion relation~\cite{Eidelman:1995ny,Jegerlehner:2017zsb,Davier:2019can,Keshavarzi:2019abf} or from lattice calculations \cite{Ce:2022eix,Conigli:2025qvh,Conigli:2026stl}.
In contrast, the second term of the last line of eq.~\eqref{eq:non-pert-Pi0}, the light-fermion loop contributions at $q^2=M_{\PZ}^{2}$, can be reliably computed in perturbation theory.

In the actual calculation of the photon vacuum polarization and the charge counterterm, we therefore should take the replacement for the light fermion loop contributions.
For the $n$-loop terms $\Pi_{\mathrm{light},(n)}$ of the perturbative expansion ($n=1, 2$): %
\begin{equation}
\Pi_{\mathrm{light},(1)}(0)\;\to\;\re\Pi_{\mathrm{light},(1)}(M_{\PZ}^{2})+\Delta\alpha(M_{\PZ}^{2}),
\qquad
\Pi_{\mathrm{light},(2)}(0)\;\to\;\re\Pi_{\mathrm{light},(2)}(M_{\PZ}^{2}),
\label{eq:hadronic-replacement}
\end{equation}
where $\Delta\alpha(M_{\PZ}^{2})$ is formally treated as of order $\mathcal{O}(\alpha)$, incorporated only in the shift of the $\mathcal{O}(\epsilon^0)$-term of the one-loop contribution, and $\Pi_{\mathrm{light},(2)}$ receives contributions from diagrams with light fermions, photons and gluons.
In the $\aze$ scheme, the charge counterterms follow from eq.~\eqref{eq:charge-ct-two-loop} with $\Pi_{\mathrm{light},(1)}(0)$ in $\delta Z_{\PA\PA,(1)}$ and $\Pi_{\mathrm{light},(2)}(0)$ in $\delta Z_{\PA\PA,(2)}$ replaced according to eq.~\eqref{eq:hadronic-replacement}, and the resulting one-loop constants $\delta Z_{e,(1)}$ and $\delta Z_{\PA\PA,(1)}$, including $\Delta\alpha(M_{\PZ}^{2})$, are used in all counterterm insertions.

\subsection{The $\MSbar$ electromagnetic coupling}
\label{sec:msbar-coupling}

The $\MSbar$ electromagnetic coupling $\bar\alpha(\mu^{2})=\bar e^{2}(\mu^{2})/(4\pi)$ is defined by subtracting ultraviolet poles together with the universal constants $\ln(4\pi)-\gamma_E$ in dimensional regularization~\cite{Denner:2019vbn}.
Here we consider a scheme where the masses and the mass-defined weak mixing angle retain their OS definitions, and all SM particles remain active (without a heavy-particle decoupling subtraction).
In $D=4-2\eps$ dimensions, the bare electromagnetic coupling relates the OS and $\MSbar$ definitions through
\begin{equation}
\alpha_{0}=\mu^{2\eps}Z_{\alpha}^{\mathrm{OS}}(\aze)\,\aze 
=\mu^{2\eps}\Big(\frac{e^{\gamma_{E}}}{4\pi}\Big)^{\eps}
\bar Z_{\alpha}(\bar\alpha)\,\bar {\alpha},
\label{eq:msbar-bare-charge-matching}
\end{equation}
where $\bar Z_{\alpha} = \bar Z_{e}^2 $ contains only ultraviolet poles after the displayed normalization factor has been extracted. 
Using the following ansatz for the $\MSbar$ renormalization constant in $\aze$, 
\begin{equation}\label{eq:ZaMS_ansatz}
Z_{\alpha}^{\MSbar}(\aze) = 
1 + \sum_{l=1}^{2} \sum_{k=1}^{l} \frac{1}{\epsilon^k}\, \aze^l\, Z_{\alpha,(l,k)}^{\MSbar}\, +\, \mathcal{O}(\aze^3)    
\end{equation}
the unknown perturbative pole coefficients are fixed by requiring that the ratio or finite remainder $Z_{\alpha}^{f}(\aze)$ is free of UV poles in the 4-dimensional limit:
\begin{equation}\label{eq:ZaMSFfactorization_as0}
Z_{\alpha}^{f}(\aze) 
=
\frac{Z_{\alpha}^{\mathrm{OS}}(\aze)}{Z_{\alpha}^{\MSbar}(\aze)}\Big|_{\epsilon \rightarrow 0} 
=  1 + \sum_{l=1}^{2} \aze^l\, Z_{\alpha,(l)}^{f}\, +\, \mathcal{O}(\aze^3) \,.
\end{equation}
This condition uniquely determines the $Z_{\alpha}^{\MSbar}(\aze)$ in \eqref{eq:ZaMS_ansatz}  and simultaneously yields a finite conversion factor $Z_{\alpha}^{f}(\aze)$ between the $\MSbar$ and OS charge renormalization schemes.
Note that whether $\big(\frac{e^{\gamma_{E}}}{4\pi}\big)^{-\eps}$ is multiplied to $Z_{\alpha}^{\mathrm{OS}}(\aze)$ in \eqref{eq:ZaMSFfactorization_as0} does not affect the 4-dimensional finite remainder $Z_{\alpha}^{f}(\aze)$.
$Z_{\alpha}^{\MSbar}(\aze)$ determined above is given in terms of a perturbative series in $\aze$, and to obtain its perturbative expansion in $\bar{\alpha}$, i.e. $\bar{Z}_{\alpha}(\bar{\alpha})$, one may use the following relations,
\begin{equation}\label{eq:ZaMSFfactorization_asbar}
 \bar{Z}_{\alpha}(\bar{\alpha}) = Z_{\alpha}^{\MSbar}(\aze), \qquad 
\aze\,  Z_{\alpha}^{f}(\aze)  = \bar{\alpha}(\aze)\,,
\end{equation}
where the second equation in \eqref{eq:ZaMSFfactorization_asbar} can be solved iteratively to obtain $\aze$ as a perturbative series in $\bar{\alpha}$ which can then be inserted into the first equation, expanded and truncated, giving the perturbative result for $\bar{Z}_{\alpha}(\bar{\alpha})$. 
Taking $\bar Z_e=\sqrt{\bar Z_\alpha}$ gives the charge counterterms $\bar Z_e(\bar{\alpha})$.~\\

For three fermion generations, the pure electroweak counterterms are
\begin{align}
\label{eq:msbar-charge-counterterms}
\delta\bar Z_{e,(1)}
&=\frac{\bar\alpha}{\pi\eps}\Big(-\frac{3}{8}+\frac{5N_{c}}{18}\Big),
\\
\delta\bar Z_{e,(2)}
&=\Big(\frac{\bar\alpha}{\pi}\Big)^{2}\Bigg\{
\frac{(20N_{c}-27)^{2}}{3456\eps^{2}}
+\frac{1}{3456(\sw^2M_{\PW}^2)\eps}
\Big[(602N_{c}-1926)M_{\PW}^{2}
\nn
&\qquad +(73N_{c}+459)M_{\PZ}^{2}
-81\sum_{\ell=e,\mu,\tau}m_{\ell}^{2}
-39N_{c}\sum_{q=u,c,\Pt}m_{q}^{2}
-21N_{c}\sum_{q=d,s,b}m_{q}^{2}\Big]\Bigg\}. \nonumber
\end{align}
Here $N_{c}=3$ is the quark colour multiplicity, and all charged-fermion Yukawa couplings are retained.
The fermion-mass terms of $\delta\bar Z_{e,(2)}$ read
\begin{equation}
\delta\bar Z_{e,(2)}\Big|_{m_{\Pf}}=-\frac{\bar\alpha}{4\pi}\,\frac{1}{16\pi^{2}\eps}\sum_{\Pf}N_{c}^{\Pf}y_{\Pf}^{2}\big[Q_{\Pf}^{2}-Q_{\Pf}T^{3}_{\Pf}+(T^{3}_{\Pf})^{2}\big],
\label{eq:msbar-yukawa-terms}
\end{equation}
where the Yukawa couplings (with both the real Higgs field and Goldstone fields)
read $y_{f}^{2}=\bar e^{2}m_{f}^{2}/(2\sw^{2}M_{\PW}^{2})$, and $N_{c}^{\Pf}=1$ for leptons and $N_{c}^{\Pf}=N_{c}$ for quarks, and $Q_{\Pf}$ and $T^{3}_{\Pf}$ are the electric charge of $\Pf$ and the third component of the weak isospin of its left-handed component. %
The bracket equals $13/36$, $7/36$ and $3/4$ for up-type quarks, down-type quarks and charged leptons, respectively.
The poles are thus independent of the masses at fixed gauge and Yukawa couplings, as required by minimal subtraction; the OS masses enter only through the tree-level relations $g=\bar e/\sw$, $g^{\prime}=\bar e/\cw$ and $y_{\Pf}$, which suffice at this order.
The top-mass term is consequently the top-Yukawa contribution to the two-loop gauge-coupling counterterm~\cite{Mihaila:2012fm,Mihaila:2012pz}. %
The double-pole coefficient of $\delta\bar Z_{e,(2)}$ equals $3/2$ times the square of the one-loop pole coefficient, as required by the renormalization group, while the simple pole, including the Yukawa terms, agrees with the pure electroweak contribution to the electromagnetic $\beta$ function obtained from the SM gauge-coupling $\beta$ functions~\cite{Machacek:1983tz,Luo:2002ey,Mihaila:2012fm,Mihaila:2012pz} (appendix~\ref{app:msbar-charge}).%
\footnote{
Since the one-loop charge counterterm depends only on $\bar\alpha$, the renormalization-group pole equations imply
\begin{equation}
Z_{\alpha}=\bar Z_{e}^{2}
=1+\frac{\bar\alpha}{\pi}\frac{\beta_{1}}{\eps}
+\Big(\frac{\bar\alpha}{\pi}\Big)^{2}\Big[\frac{\beta_{1}^{2}}{\eps^{2}}+\frac{\beta_{2}}{2\eps}\Big]+\mO(\bar\alpha^{3}).
\end{equation}
Here $\beta_{1}$ and $\beta_{2}$ are defined by $\mu^{2}\,d\bar\alpha/d\mu^{2}=\beta_{1}\bar\alpha^{2}/\pi+\beta_{2}\bar\alpha^{3}/\pi^{2}+\mO(\bar\alpha^{4})$ in four dimensions.
Expanding $\bar Z_{e}=\sqrt{Z_{\alpha}}$ gives the one-loop pole coefficient $\beta_{1}/2$ and the two-loop double-pole coefficient $3\beta_{1}^{2}/8=\frac{3}{2}(\beta_{1}/2)^{2}$.
}

\section{Computation of the renormalization constants}
\label{sec:RCs}

The calculation of the two-loop EW renormalization constants requires the Higgs tadpole, the scalar and transverse-vector self-energies, and the chiral fermion form factors at the relevant mass shells and at zero momentum.
Their first derivatives determine field constants, and second derivatives of one-loop functions enter the complex-pole expansion.
The gauge-fixing and tadpole prescriptions are specified in appendix~\ref{app:GF-Tadpole}.

The counterterm Lagrangian through two loops is generated with \textsc{FeynRules}~\cite{Alloul:2013bka} as well as an independent in-house implementation, by applying the renormalization transformations of section~\ref{sec:conventions} to the classical Lagrangian underlying the \textsc{FeynArts} model file \texttt{SM.mod}, with the gauge fixing of appendix~\ref{sec:gauge_fixing} and the tadpoles treated in the PRTS (appendix~\ref{app:tadpole}).
The Feynman diagrams and amplitudes are generated with \textsc{FeynArts}~\cite{Hahn:2000kx}, separately in the \FT{} and in the Landau gauge.

The computation of the counterterms has been carried out with two independent tool chains, and we found perfect agreement of the results between them. 
The first tool chain performs the Dirac and Lorentz algebra and the projection onto form factors are with \textsc{CalcLoop}~\cite{calcloop} using dimensional regularization~\cite{tHooft:1972tcz,Bollini:1972ui} to regularize divergences in the loop integrals. 
As explained in the introduction, for the calculation of SM counterterms at NNLO it is sufficient to use an anticommuting $\gamma_5$ in dimensional regularization.
The scalar integrals are reduced to master integrals with integration-by-parts identities~\cite{Chetyrkin:1981qh,Tkachov:1981wb,Laporta:2000dsw}, using \textsc{Kira}~\cite{Maierhofer:2017gsa,Klappert:2020nbg} and \textsc{Blade}~\cite{Guan:2019bcx,Guan:2024byi}.
The derivatives of the self-energies with respect to the external invariant are obtained in two ways.
In the first, the master integrals are expanded about the required real-valued kinematic point in generalized power-logarithmic series (keeping the full $\epsilon$-dependence in the power factors), which solve their differential equations~\cite{Kotikov:1990kg,Remiddi:1997ny,Gehrmann:1999as,Moriello:2019yhu} with boundary values from the auxiliary-mass-flow method~\cite{Liu:2017jxz,Liu:2021wks} implemented in \textsc{AMFlow}~\cite{Liu:2022chg,Huang:2026rjb}, and the derivatives are read off from the series coefficients.
In the second, the self-energy amplitudes are differentiated at the loop-integrand level after which the external momentum is set to its on-shell value or to zero \textit{before} carrying out the dimensionally-regularized loop integration. 
In both ways, the infrared-singular derivatives at photonic and gluonic thresholds are defined in dimensional regularization by analytic continuation in $D$.\footnote{Both methods are systematic and generally applicable, which were employed, \emph{e.g.}~in the recent derivation of mixed QCD--QED corrections to on-shell quark field renormalization through three loops~\cite{Chen:2026jid}.}
At $s=p^{2}\neq0$ the projected form factors are differentiated with $\mathrm{d}/\mathrm{d}s=(p\cdot\partial_{p})/(2s)$, which raises propagator powers within the same integral families, and at $p=0$ the operator $(\partial_{p}\cdot\partial_{p})/(2D)$ is applied to the integrands before $p$ is set to zero, which leads to vacuum integrals~\cite{Davydychev:1992mt,Freitas:2014hra}.
The self-energies, the tadpole and their derivatives are obtained as linear combinations of master integrals, with coefficients rational in $D$, in the masses and in $\sw$, separately for each gauge, and each constant as a polynomial in the real and imaginary parts of these quantities; the master integrals, which include elliptic sectors, are evaluated numerically to high precision.

The second, independent, calculation uses in-house routines for the Lorentz and Dirac algebra, and it performs the reduction to master integrals using the method of ref.~\cite{Weiglein:1993hd} and an in-house integration-by-parts reduction program. Derivatives of master integrals are computed as described above. 
The master integrals themselves are evaluated numerically with TVID~2 \cite{Bauberger:2019heh}.

Results for the renormalization constants are obtained with massless neutrinos, in one set with all quark and charged-lepton masses and in another set with massless light fermions and a massive top quark, in the \FT{} and Landau gauges, for all field prescriptions of sections~\ref{sec:unstable-bosons} and~\ref{sec:unstable-fermions} and in the $\aze$, $\amz$ and $\MSbar$ schemes.
The mixed QCD--EW constants of $\mO(\alpha\as)$ are obtained in the same way with all charged-fermion masses. %
For the set with massless light fermions and a massive top quark, the renormalization constants in the \FT{} gauge, with prescription~(II) and in the $\aze$ scheme, are publicly available at \url{https://github.com/EW2L/EWRC2L-single-massive-fermion}, 
and the remaining sets will be made publicly available in the future.
They are given as formulas in scalar one- and two-loop (master) integrals, including the one-loop constants through $\mO(\eps^{2})$ and the $\mO(\alpha\as)$ constants, together with the definitions and the numerical values of the integrals at a benchmark point.

\section{Application to Higgs decay to $b$-quarks at NNLO}
\label{sec:applications}

As an application of the renormalization constants provided in sections~\ref{sec:OSrenormalizaiton}--\ref{sec:RCs}, we calculate the NNLO EW and mixed QCD--EW corrections, \emph{i.e.} the corrections of relative order $\alpha^{2}$ and $\alpha\as$, to the Higgs decay $\Hbb$. %
The decay $\Hbb$ dominates the Higgs-boson width, with a branching ratio of about $58\%$~\cite{Bagnaschi:2025lyh}, and gives direct access to the bottom-quark Yukawa coupling~\cite{Aaboud:2018zhk,Sirunyan:2018kst}.
The QCD corrections to $\Hbb$ are known through $\mO(\as^{4})$ for massless quarks~\cite{Baikov:2005rw,Herzog:2017dtz}; with the full dependence on the bottom-quark mass, they were previously known through $\mO(\as^{2})$~\cite{Bernreuther:2018ynm,Primo:2018zby,Behring:2019oci,Wang:2023xud}, through $\mO(\as^{3})$ for the contributions induced by the top-quark Yukawa coupling~\cite{Mondini:2020uyy,Wang:2024ilc} and at $\mO(\as^{4})$ for those quadratic in this coupling~\cite{Wang:2026zfy}.
The first full calculation perturbative QCD corrections to $\Hbb$ with massive $b$-quarks through $\mathcal{O}(\alpha_s^4)$ has recently been completed in ref.~\cite{Chen:2026gls}.
Beyond the complete one-loop EW corrections to $H\to f\bar f$~\cite{Fleischer:1980ub,Bardin:1990zj,Dabelstein:1991ky,Kniehl:1991ze}, previous calculations for $\Hbb$ include the mass-enhanced terms in the heavy-top limit at $\mO(\alpha\as)$~\cite{Kwiatkowski:1994cu,Kniehl:1994ju} and $\mO(\alpha^{2})$~\cite{Butenschoen:2006ns} and in the heavy-Higgs limit at $\mO(\alpha^{2})$~\cite{Durand:1994pk,Ghinculov:1994se}, as well as the QED corrections of $\mO(\alpha\as)$ and $\mO(\alpha^{2})$~\cite{Kataev:1997cq}.
The mixed $\mO(\alpha\as)$ correction is known at leading power in the bottom-quark mass, with its weak part obtained by asymptotic expansions~\cite{Mihaila:2015lwa}.
According to the 2026 update of the European Strategy for Particle Physics~\cite{deBlas:2025gyz,deBlas:2026vrz}, the intrinsic theory uncertainty is projected, in the conservative scenario, to decrease from below $0.4\%$ to $0.2\%$ for the $\Hbb$ width, which requires the complete corrections of $\mO(\alpha^{2})$ and $\mO(\alpha\as)$.

\subsection{Calculation setup}
\label{sec:calculation}

The benchmark input parameters are
\begin{align}
\label{eq:SMinput}
& M_{\PW}^{\mathrm{BW}}=80.3625~\mathrm{GeV}, &
& M_{\PZ}^{\mathrm{BW}}=91.1879~\mathrm{GeV}, &
& \Mbar_{\PH}=125.13~\mathrm{GeV}, \nn
& \Gamma_{\PW}^{\mathrm{BW}}=2.14~\mathrm{GeV}, &
& \Gamma_{\PZ}^{\mathrm{BW}}=2.4955~\mathrm{GeV}, &
& \overline\Gamma_{\PH}=3.0\times10^{-3}~\mathrm{GeV}, \nn
& m_e=0.51099895069~\mathrm{MeV}, &
& m_\mu=0.1056583755~\mathrm{GeV}, &
& m_\tau=1.77693~\mathrm{GeV}, \nn
& m_u=2.16~\mathrm{MeV}, &
& m_c=1.65~\mathrm{GeV}, &
& m_{\Pt}=172.6~\mathrm{GeV}, \nn
& m_d=4.70~\mathrm{MeV}, &
& m_s=0.0929~\mathrm{GeV}, &
& m_b=4.788~\mathrm{GeV}, \nn
& \alpha(0)=1/137.035999177, &
& \Delta\alpha^{(5)}_{\mathrm{had}}(M_{\PZ}^2)=0.02758, &
& \as(\Mbar_{\PH})=0.112677.
\end{align}
The masses and Yukawa couplings of all charged fermions are renormalized on shell, with the top-quark mass $m_{\Pt}=\re\mu_{\Pt}$ of eq.~\eqref{eq:top-pole-def}, while for the $u$, $d$ and $s$ quarks the $\MSbar$ masses~\cite{ParticleDataGroup:2026mpi} are formally used as input values for the on-shell masses (which serve the technical role of intermediate IR/collinear mass regulators and on which the total inclusive width is not sensitive).
The Breit--Wigner parameters of the $W$ and $Z$ bosons, which refer to a running width, are converted to pole parameters through\footnote{A similar translation would be needed for the Higgs and top-quark masses, but since the numerical effects are small compared to the current experimental uncertainties, we ignore these effects here.}~\cite{Bardin:1988xt,Denner:2019vbn}
\begin{equation}
\Mbar_{V}=\frac{M_{V}^{\mathrm{BW}}}{\sqrt{1+(\Gamma_{V}^{\mathrm{BW}}/M_{V}^{\mathrm{BW}})^{2}}},\qquad
\Gabar_{V}=\frac{\Gamma_{V}^{\mathrm{BW}}}{\sqrt{1+(\Gamma_{V}^{\mathrm{BW}}/M_{V}^{\mathrm{BW}})^{2}}},\qquad V=\PW,\PZ,
\label{eq:line-shape-pole-conversion}
\end{equation}
which gives $M_{\PZ}^{\mathrm{BW}}-\Mbar_{\PZ}=34.1\MeV$ and $M_{\PW}^{\mathrm{BW}}-\Mbar_{\PW}=28.5\MeV$ and the pole parameters
\begin{align}
& \Mbar_{\PW}=80.33402~\mathrm{GeV}, &
& \Mbar_{\PZ}=91.15377~\mathrm{GeV}, 
\nn
& \Gabar_{\PW}=2.13924~\mathrm{GeV}, &
& \Gabar_{\PZ}=2.49457~\mathrm{GeV}, 
\label{eq:hbb-pole-inputs}
\end{align}

We present benchmark results in the $\aze$, $\amz$ and $\bar{\alpha}_{\MSbar}$ schemes, which differ only in the renormalization of the electric charge: 
\begin{enumerate}[label=(\roman*)]

\item $\aze$ scheme: the charge is renormalized in the Thomson limit, eqs.~\eqref{eq:charge-ct-two-loop}, with the light-fermion vacuum polarization at zero momentum expressed through $\Delta\alpha(M_{\PZ}^{2})$ via eq.~\eqref{eq:hadronic-replacement}.

\item $\amz$ scheme: 
the light-fermion running of $\alpha$, including its non-perturbative hadronic part, is absorbed into the input coupling
\begin{equation}
\amz=\frac{\aze}{1-\Delta\alpha(M_Z^2)}=\frac{1}{128.94020},
\label{eq:electromagnetic-input-couplings}
\end{equation}
where $\Delta\alpha(M_{\PZ}^{2})=0.0590779$ is the sum of the leptonic contribution $\Delta\alpha_{\mathrm{lep}}(M_{\PZ}^{2})=0.0314979$ at four loops in QED~\cite{Steinhauser:1998rq,Sturm:2013uka} and of $\Delta\alpha^{(5)}_{\mathrm{had}}(M_{\PZ}^{2})=0.02758$~\cite{Davier:2019can,ParticleDataGroup:2026mpi}, rescaled to $\as(M_{\PZ})=0.1180$.
The charge counterterms in the $\amz$ scheme are exactly the same as for their counterparts in the $\aze$ scheme, with the light-fermion contribution $\Delta\alpha(M_{\PZ}^{2})$ set to zero and the coupling $\aze$ replaced by $\amz$.

\item $\MSbar$ scheme: 
the coupling $\bar\alpha(\mu^{2})$ follows from the equality of the bare charges, eqs.~\eqref{eq:msbar-bare-charge-matching} and \eqref{eq:ZaMSFfactorization_asbar}, 
and its numerical value at the pole mass of the decaying boson is chosen to be derived by matching to the $\amz$ scheme (in view of their closeness),
\begin{equation}
\bar\alpha(\Mbar_{\PH}^{2})^{-1}=127.922.
\label{eq:msbar-value}
\end{equation}

\end{enumerate}

A fully inclusive decay corresponds to the absorptive part of a two-point self-energy function.
The contributing diagrams that may call for non-trivial treatment of a (quasi) anticommuting $\gamma_{5}$ in dimensional regularization must have at least two closed fermion chains with an odd number of $\gamma_{5}$ each. 
For gauge-boson propagators, the diagrams of this kind need to contain a pair of closed fermion triangle loops connected by two bosons~\cite{Mihaila:2012pz,Chen:2024hlv} starting from three-loop order. 
In the case of the inclusive decay width of $\Hbb$, both closed fermion triangle loops in this kind of diagram feature, respectively, an explicit factor of fermion mass squared and have no (UV) divergence at all; consequently, the situation is even simpler: the same finite numbers follow irrespective of whether the $\gamma_{5}$ anchor points chosen for different diagrams of this kind are correlated. 
The amplitudes are generated, reduced to master integrals and evaluated with the tools of section~\ref{sec:RCs}, and the phase-space integrals are treated as cut loop integrals with reverse unitarity~\cite{Anastasiou:2002yz}.

\subsection{Numerical results}
\label{sec:results}

In this section, we give decay rates evaluated at the real part of the complex pole, $s=\Mbar^{2}$, with the real field constants of prescription~(II)~\eqref{eq:boson-field-constants-real} computed using the \FT{} gauge. 
With the residue factor $R_{p}$ in~\eqref{eq:residue-boson} of the decaying boson, we write 
\begin{equation}
\Gamma_{f}=|R_{p}|\,\Gamma^{\mathrm{(II)}}_{f}=\Gamma^{\mathrm{(II)}}_{f}+\Gamma^{(0)}_{f}K_{\mathrm{res}}+\mO(\alpha^{3}\Gamma^{(0)}_{f}),
\qquad
K_{\mathrm{res}}=\frac{1}{2}\big[\im\Sigma^{\prime}_{(1)}(\Mbar^{2})\big]^{2},
\label{eq:residue-width}
\end{equation}
where $\Gamma^{\mathrm{(II)}}_{f}$ is the width at $s=\Mbar^{2}$ without this residue factor and $\Gamma^{(0)}_{f}$ is the lowest-order width.
For each input scheme, the tabulated width is%
\begin{equation}
\Gamma_{f}
=
\Gamma^{(0)}_{f}\Big[1+K^{(1)}_{\mathrm{QCD}}+K^{(1)}_{\mathrm{EW}}
+K^{(2)}_{\mathrm{QCD\text{-}EW}}+K^{(2)}_{\mathrm{EW}}\Big],
\label{eq:width-expansion}
\end{equation}
where $\Gamma^{(0)}_{f}$ is the lowest-order width, the four coefficients are of relative order $\as$, $\alpha$, $\alpha\as$ and $\alpha^{2}$, respectively, $K^{(2)}_{\mathrm{EW}}$ contains $K_{\mathrm{res}}$, and pure QCD corrections beyond $\mO(\as)$ are not included. 
At NNLO, the renormalized double-virtual, real--virtual and double-real contributions need to be combined consistently to obtain infrared-finite results.
In the inclusive rates, the four-fermion final-state contributions of $\mO(\alpha^{2})$ and $\mO(\alpha\as)$ are part of $K^{(2)}_{\mathrm{EW}}$ and $K^{(2)}_{\mathrm{QCD\text{-}EW}}$, respectively. %
We only include the amplitudes in which an additional pair of any charged fermion lighter than the top quark is produced by a virtual photon radiated off the charged particles of the lowest-order decay, with the exchange terms of identical fermions, and at $\mO(\alpha\as)$ their interference with the gluon-mediated amplitudes.
These contributions combine with the virtual light-fermion loops to cancel the final-state collinear mass singularities. 
The same $\mO(\alpha\as)$ mixed corrections are obtained in both Feynman and Landau gauges considered here.
The other four-fermion amplitudes, mediated by $Z$, $W$ or Higgs bosons or with the Higgs boson coupled to the additional pair, are not included here (which are not needed here for the cancellation of the mass singularities). %

In table~\ref{tab:hbb_res}, we show the $\Hbb$ width of eq.~\eqref{eq:width-expansion} term by term in the $\aze$, $\amz$ and $\MSbar$ schemes.
The NLO QCD correction of $-35.6\%$ is dominated by the logarithm of $m_{b}/\Mbar_{\PH}$ that the on-shell Yukawa coupling leaves in the coefficients~\cite{Braaten:1980yq,Drees:1990dq}.
The NLO EW correction is positive in the $\aze$ scheme and negative in the $\amz$ and $\MSbar$ schemes, whose couplings absorb the running of $\alpha$ and raise the lowest-order width by $6.3\%$ and $7.1\%$ compared to $\Gamma^{\rm LO}_{\aze}$.
The mixed correction is dominated by the product $K^{(1)}_{\mathrm{QCD}}K^{(1)}_{\mathrm{EW}}$; the remainder, $+0.28\%$ to $+0.30\%$, hardly depends on the scheme.
The NNLO EW correction, $+0.24\%$ to $+0.47\%$, is about an order of magnitude below the NLO EW correction.
The spread $(\Gamma_{\max}-\Gamma_{\min})/\Gamma_{\mathrm{mean}}$ of the three schemes is $6.8\%$ at LO and still $4.2\%$ at NLO, since the QCD correction multiplies the lowest-order scheme dependence; the mixed corrections compensate the scheme dependence of the QCD correction and reduce the spread to $0.15\%$.
The NNLO EW corrections increase the spread to $0.25\%$, mostly because terms of $\mO(\alpha^{2}\as)$ are missing: multiplying the $\mO(\alpha^{2})$ coefficients by $1+K^{(1)}_{\mathrm{QCD}}$ reduces it to $0.11\%$.
At NNLO the $\amz$ and $\MSbar$ results differ by $0.05\%$, and the $\aze$ result lies $0.20\%$ below the $\amz$ result. 
\begin{table}[tbp]
\centering
\renewcommand{\arraystretch}{1.2}
\begin{tabular}{@{}l r r r r r r@{}}
\toprule
 & \multicolumn{2}{c}{$\aze$} & \multicolumn{2}{c}{$\amz$} & \multicolumn{2}{c}{$\bar\alpha(\Mbar_{\PH}^{2})$}\\
\cmidrule(lr){2-3}\cmidrule(lr){4-5}\cmidrule(lr){6-7}
Contribution & $\Gamma$ [MeV] & $K$ [\%] & $\Gamma$ [MeV] & $K$ [\%] & $\Gamma$ [MeV] & $K$ [\%]\\
\midrule
LO & $5.3993$ &  & $5.7383$ &  & $5.7840$ &  \\
NLO QCD & $3.4777$ & $-35.591$ & $3.6960$ & $-35.591$ & $3.7255$ & $-35.591$ \\
NLO EW & $3.5851$ & $+1.990$ & $3.4571$ & $-4.164$ & $3.4379$ & $-4.971$ \\
NNLO QCD--EW & $3.5620$ & $-0.428$ & $3.5592$ & $+1.780$ & $3.5567$ & $+2.053$ \\
NNLO EW & $3.5748$ & $+0.238$ & $3.5820$ & $+0.397$ & $3.5838$ & $+0.469$ \\
\bottomrule
\end{tabular}
\caption{
Partial width of $\Hbb$, eq.~\eqref{eq:width-expansion}, evaluated at the real part of the complex pole with the field constants of prescription~(II) and the residue factor of eq.~\eqref{eq:residue-width} in \FT{} gauge, in the three input schemes.
The widths are cumulative, and $K$ is the coefficient that the row adds, relative to the lowest-order width of the same column.
}
\label{tab:hbb_res}
\end{table}

As checks against the literature, the NLO QCD correction to $\Hbb$ agrees with the analytic result~\cite{Braaten:1980yq,Drees:1990dq}.
At $\mO(\alpha\as)$, our $\Hbb$ coefficient, converted to the scheme of ref.~\cite{Mihaila:2015lwa} and supplemented by the interference of the gluon-mediated with the $Z$- and $HZZ$-mediated $b\bar bb\bar b$ amplitudes included there, agrees with the result of that reference up to the bottom-mass corrections that it neglects.
The uncertainty is dominated by the bottom-mass corrections not contained in ref.~\cite{Mihaila:2015lwa}.

\bigskip
Before ending this section, let us make a quick comment on the calculation of $H \to b\bar{b} +X$ with light or massless $b$-quarks. 
In the limit of taking the $b$-quark propagator massless but retaining a non-zero $b$-quark Yukawa coupling, $H \to b\bar{b} +X$ could not be completely isolated and separated from those Higgs decay channels without $b$-quarks in the final state from the viewpoint of IR-finiteness. %
Other than switching to the total finite Higgs decay width, a technically infrared finite result can still be obtained if one restricts to the so-called `non-singlet type' contributions to $H \to b\bar{b} +X$ where the final-state $b$-quarks must couple \textit{directly} to the decaying Higgs via Yukawa coupling. 
Even with this limitation, the final states $b\bar bf\bar f$ of section~\ref{sec:results} must also  be included for the cancellation of infrared divergences. 
We have explicitly verified this point up to NNLO in the electroweak.

\section{Conclusions}
\label{sec:conclusions}

In this paper, we have formulated a framework for the two-loop on-shell renormalization of the electroweak sector of the SM and obtained a complete set of renormalization constants ready for practical calculations, which in particular allows direct treatment of scattering amplitudes with external unstable particles.
We provide a complete set of renormalization constants, ready for use in the \FT{} and Landau gauges, in the $\aze$, $\amz$ and $\bar{\alpha}$ schemes and for all field prescriptions, with and without the light-fermion masses, and will make them publicly available.
The masses of the $W$, $Z$ and Higgs bosons and of the top quark are defined by the complex poles of their propagators, and the pole conditions are expanded about the real axis, so that all self-energies are evaluated at real momenta.
The pole conditions fix the mass counterterms and the widths, whereas the normalization of an unstable field is a convention.
We provide three prescriptions for the field constants of the bosons and two for the left- and right-handed field constants of the top quark, together with the residue factors that real field constants leave in the amplitudes.
The electric charge is renormalized in the Thomson limit, with the light-fermion vacuum polarization at zero momentum expressed through the measured $\Delta\alpha(M_{\PZ}^{2})$, and the corresponding counterterms through two loops are also given for the $\amz$ and $\bar{\alpha}$ schemes. 
The renormalization constant defining $\bar{\alpha}$ depends not only on the masses of gauge bosons but also features power dependence on the masses of charged fermions arising from the Yukawa couplings (with both the real Higgs field and Goldstone fields).  
The constants have been determined in the \FT{} and Landau gauges, for all field prescriptions and charge schemes, with and without the light-fermion masses, and will be made publicly available.
As benchmark applications, we have computed the NNLO EW and mixed QCD--EW corrections to $\Hbb$ in the $\aze$, $\amz$ and $\bar{\alpha}$ schemes for the electromagnetic coupling. 
In the \FT{} gauge, the NNLO EW corrections amount to $+0.24\%$ to $+0.47\%$ of the lowest-order decay rate in the three schemes.
The spread of the three schemes decreases from $6.8\%$ at lowest order to $0.25\%$ at NNLO.

\noindent
\acknowledgments

We are grateful to Xin Guan for providing handy private scripts for manipulating loop integrals. 
We gratefully acknowledge Stefan Dittmaier, Alessandro Vicini, Qian Song and Lisong Chen for helpful discussions. 
We thank Jian Wang and Wenlong Sang for cross-checking $\mO(\alpha\as)$ corrections to $\Hbb$.
The work of L.C., H.Y.H.~and Z.L.~was supported by the National Natural Science Foundation of China under contract No.~12675122, No.~12321005 and in part by grants from the Department of Science and Technology of Shandong province tsqn202312052 and 2024HWYQ-005.
The work of Y.Q.M.~and A.T.~was supported by the National Natural Science Foundation of China under contract No.~12325503.
The work of X.~C.~was supported by the Swiss National Science Foundation (SNSF) under contract 200020$\_$219367 and partly by the UZH Postdoc Grant No.~[FK-25-104].

Generative AI agents were used, under the supervision of the authors, for maintenance (mainly bug-fixing, optimization and automation) of some, but not all, initial human-developed complete implementations of the computations in this work based on the packages described in section~\ref{sec:RCs}.
These AI agents were also used to polish the manuscript.
The authors take full responsibility for all calculations and for the content of the manuscript.

\appendix

\section{Gauge fixing and the tadpole scheme}
\label{app:GF-Tadpole}

For the sake of completeness and for the reader's convenience, we recapitulate here in a compact way the gauge fixing adopted in our calculation and the corresponding renormalization of the gauge parameters, closely following ref.~\cite{Freitas:2002ja}, and the prescription employed to fix the tadpole counterterms closely following refs.~\cite{Denner:1991kt,Denner:2018opp,Dittmaier:2022maf}.

\subsection{Gauge fixing} 
\label{sec:gauge_fixing}

We use the gauge-invariant electroweak Lagrangian of eq.~(22) of ref.~\cite{Denner:2019vbn} and extend the \textsc{FeynArts} model file \texttt{SM.mod} by the counterterm vertices required through two loops.
We choose the bare gauge-fixing Lagrangian such that, expressed in renormalized fields and gauge-fixing parameters, it has the standard linear $R_{\xi}$ form. 
The gauge-fixing term with bare fields and parameters reads
\begin{align}
\mathcal L_{\mathrm{gf},0}={}&-\frac12\big[(F_0^A)^2+(F_0^Z)^2+F_0^+F_0^-+F_0^-F_0^+\big],
\label{eq:gauge-fixing-functions}
\end{align}
with
\begin{align*}
F_0^A={}&(\xi_{1,0}^A)^{-1/2}\partial_\mu A_0^\mu+\frac{\xi_0^{AZ}}{2}\partial_\mu Z_0^\mu,
\qquad
F_0^Z={}(\xi_{1,0}^Z)^{-1/2}\partial_\mu Z_0^\mu+\frac{\xi_0^{ZA}}{2}\partial_\mu A_0^\mu-(\xi_{2,0}^Z)^{1/2}M_{Z,0}\chi_0,
\nn
F_0^\pm={}&(\xi_{1,0}^W)^{-1/2}\partial_\mu W_0^{\pm\mu}\mp i(\xi_{2,0}^W)^{1/2}M_{W,0}\phi_0^\pm,
\end{align*}
where the two bare parameters of each massive gauge field allow its vector and Goldstone terms to be renormalized differently, and $\xi_0^{AZ}$ and $\xi_0^{ZA}$ compensate the photon--$Z$ mixing of the field renormalization.
The renormalization condition of $\mathcal L_{\mathrm{gf},0}$ in~\eqref{eq:gauge-fixing-functions} taking the usual $R_\xi$ form once written in terms of one renormalized parameter $\xi_A$, $\xi_Z$, $\xi_W$ per gauge boson, namely 
\begin{align}
\mathcal{L}_{\mathrm{gf},0}
={}&
-\frac{1}{2\xi_A}
 \left(\partial_\mu A^\mu\right)^2
-\frac{1}{2\xi_Z}
 \left(\partial_\mu Z^\mu-\xi_Z M_Z\chi\right)^2
\nonumber\\
&-\frac{1}{\xi_W}
 \left(\partial_\mu W^{+\mu}-i\xi_W M_W\phi^+\right)
 \left(\partial_\nu W^{-\nu}+i\xi_W M_W\phi^-\right).
\label{eq:Rxi-gauge-fixing}
\end{align}
is satisfied by the following renormalization equations for bare gauge parameters: 
\begin{align}
&
\begin{pmatrix}\xi_A^{-1/2}&0\\0&\xi_Z^{-1/2}\end{pmatrix}
=
\begin{pmatrix}
(\xi_{1,0}^A)^{-1/2}&\tfrac12\xi_0^{AZ}\\
\tfrac12\xi_0^{ZA}&(\xi_{1,0}^Z)^{-1/2}
\end{pmatrix}
\begin{pmatrix}
Z_{AA}^{1/2}&\tfrac12\delta Z_{AZ}\\
\tfrac12\delta Z_{ZA}&Z_{ZZ}^{1/2}
\end{pmatrix},
\nn
&
\xi_Z=\xi_{2,0}^Z\frac{M_{Z,0}^2}{M_Z^2}Z_\chi,
\qquad
\xi_W={}\frac{\xi_{1,0}^W}{Z_W}=\xi_{2,0}^W\frac{M_{W,0}^2}{M_W^2}Z_\phi,
\label{eq:gauge-parameter-renormalization}
\end{align}
where $Z_\chi$ and $Z_\phi$ are the field constants of the would-be Goldstone bosons, $\chi_0=Z_\chi^{1/2}\chi$ and $\phi_0^\pm=Z_\phi^{1/2}\phi^\pm$.
As a consistency check, we have rederived the two- and three-point vertices from the adopted Lagrangian and find complete agreement with the Feynman rules implemented in \texttt{SM.mod}.
With the $R_\xi$ form~\eqref{eq:Rxi-gauge-fixing}, the tree-level propagators of the renormalized gauge fields then take the form
\begin{equation}
i\Delta^{V}_{\mu\nu}(k)=i\,\frac{-g_{\mu\nu}+k_\mu k_\nu/k^2}{k^2-M_V^2}-i\,\frac{k_\mu k_\nu}{k^2}\,\frac{\xi_V}{k^2-\xi_V M_V^2},
\label{eq:Gauge-boson-propagator-Rxi}
\end{equation}
with $V=A,Z,W$ and $M_A=0$.

Although the gauge-fixing term $\mathcal L_{\mathrm{gf},0}$ in~\eqref{eq:Rxi-gauge-fixing} as a whole generates no counterterms, the bare and renormalized gauge parameters differ. 
Expanding the bare gauge parameters w.r.t. renormalized ones multiplied by their renormalization constants in eq.~\eqref{eq:gauge-parameter-renormalization}, these constants could utterly be expressed in terms of the mass and field renormalization constants of gauge bosons and Goldstones.
Through eq.~\eqref{eq:gauge-parameter-renormalization}, gauge-dependent quantities depend on the Goldstone field constants, which we fix at one loop on the Goldstone mass shells, $\delta Z_{\chi,(1)}=-\re\Sigma^{\prime}_{\chi,(1)}(\xi_Z M_Z^2)$ and $\delta Z_{\phi,(1)}=-\re\Sigma^{\prime}_{\phi,(1)}(\xi_W M_W^2)$.
In the \FT{} gauge, this choice affects, for example, the two-loop tadpole and mass counterterms, whereas in the Landau gauge it drops out because $\xi_{2,0}^Z$ and $\xi_{2,0}^W$ vanish.
Since physical quantities do not depend on the gauge parameters, an error in the gauge-parameter counterterms would show up as field constants of internal gauge and Goldstone bosons in the result.
In our decay widths, the field constants of all fields that occur only as internal lines cancel, except that $\delta Z_{AA}$ and $\delta Z_{ZA}$ remain through the gauge-independent charge counterterm of eq.~\eqref{eq:charge-ct-two-loop}~\cite{Degrassi:2003rw,Dittmaier:2021loa}.

\subsection{Tadpole scheme}
 \label{app:tadpole}

In a theory with spontaneously broken symmetries, such as the SM, the minimum of the scalar potential is shifted by radiative corrections in the form of tadpole diagrams (scalar one-point diagrams). In the OS scheme, where the scalar potential parameters are not independent inputs, one is free to choose counterterms for these tadpoles without affecting any physical results\footnote{Results in the $\MSbar$ scheme, on the other hand, depend on the adopted tadpole renormalization scheme.}.
For the sake of completeness and for the reader's convenience, we recapitulate here in a compact way the prescription adopted to fix the tadpole counterterms, closely following refs.~\cite{Denner:1991kt,Denner:2018opp,Denner:2019vbn,Dittmaier:2022maf}.

In the parameter-renormalized tadpole scheme (PRTS) used here,
we write the bare Higgs doublet as
$\Phi_0=\big(\phi_0^+,(v_0+H_0+i\chi_0)/\sqrt2\big)^{\mathrm T}$, with $v_0$ an unspecified expansion point.
The bare potential
$V_0=-\mu_0^2\Phi_0^\dagger\Phi_0
+\frac{\lambda_0}{4}(\Phi_0^\dagger\Phi_0)^2$
generates the linear Lagrangian term $t_0H_0$ with 
\begin{align}
t_0&=t+\delta t=v_0\left(\mu_0^2-\frac{\lambda_0}{4}v_0^2\right).
\label{eq:tadpole-parameter-hhy}
\end{align}
The tree-level term $t$ and counterterm $\delta t$ are fixed through the minimum of the renormalized effective potential $V_{\mathrm{eff,R}}$ in which the loop corrections are included.
This is equivalent to demanding that $V_{\mathrm{eff,R}}$ has a minimum when all dynamical fields $H,\, \chi,\,\phi$ are zero,
\begin{equation}
\Gamma_{\mathrm R}^H
=T^H+Z_H^{1/2}(
t+\delta t)
=-\left.
\frac{\partial V_{\mathrm{eff,R}}}{\partial v}
\right|_{H=\chi=\phi^+=0}=0 \, ,
\label{eq:tadpole-condition}
\end{equation}
where the renormalized quantities are defined as $v_0=v+\delta v,\, H_0=Z_H^{1/2}H$, $\chi_0 = Z_\chi^{1/2}\chi$, $\phi_0^\pm = Z_\phi^{1/2} \phi^\pm$, with $v$ representing the field value at the true minimum of the renormalized effective potential.
Moreover, the quantity $T^H$ denotes the loop contributions to the amputated 1PI Higgs one-point vertex, including the loop diagrams and sub-loop counterterm insertions. %
Therefore, expanding \eqref{eq:tadpole-condition} order by order in perturbation theory yields
\begin{align}
    t = 0 \,,\qquad  \delta t_{(n)} = -\widetilde{T}_{(n)}^H
\label{eq:treeAnd1loop-tadpole-Relation}
\end{align}
in which $\widetilde{T}^H \equiv Z_H^{-1/2}T^H$. 
The remaining terms in the scalar potential are also affected by the tadpole renormalization. 
To see this, let us first replace Lagrangian parameters by mass parameters. The bare Higgs mass is defined by extracting the coefficient of the $-\frac12H_0^2$ term in the bare Lagrangian $\mathcal L_0$,
\begin{equation}
M_{\PH,0}^2=-\mu_0^2+\frac34\lambda_0v_0^2.
\label{eq:prts-higgs-mass}
\end{equation}
Using eqs.\eqref{eq:tadpole-parameter-hhy}, \eqref{eq:treeAnd1loop-tadpole-Relation} and \eqref{eq:prts-higgs-mass} one could determine the scalar-potential parameters as
\begin{equation}
\lambda_0=\frac{2M_{\PH,0}^2}{v_0^2}+\frac{2\delta t}{v_0^3},
\qquad
\mu_0^2=\frac{M_{\PH,0}^2}{2}+\frac{3\delta t}{2v_0}.
\end{equation}
The remaining bare masses retain their standard parametrizations,
\begin{equation}
M_{\PW,0}=\frac{g_{2,0}v_0}{2},
\qquad
M_{\PZ,0}=\frac{v_0}{2}\sqrt{g_{1,0}^2+g_{2,0}^2},
\qquad
m_{f,0}=\frac{y_{f,0}v_0}{\sqrt2}.
\label{eq:prts-other-masses}
\end{equation}
Finally, substituting 
these relations into the bare Lagrangian, one finds that following terms proportional to $\delta t$~\cite{Denner:2019vbn}:
\begin{align}
\delta\mathcal L_{\delta t,0}^{\mathrm{PRTS}}={}&
\delta t\,H_0
+\frac{e_0\,\delta t}{4s_{\mathrm{W},0}M_{\PW,0}}
 \big(2\phi_0^+\phi_0^-+\chi_0^2\big)
-\frac{e_0^2\delta t}{8s_{\mathrm{W},0}^2M_{\PW,0}^2}
 H_0\big(2\phi_0^+\phi_0^-+H_0^2+\chi_0^2\big)
\nn
&-\frac{e_0^3\delta t}{64s_{\mathrm{W},0}^3M_{\PW,0}^3}
 \big(2\phi_0^+\phi_0^-+H_0^2+\chi_0^2\big)^2,
\end{align}
from which one could distinguish that $\delta t$ enters only the quadratic terms of the would-be Goldstone bosons and the cubic and quartic scalar couplings.
Re-expressing it in renormalized quantities and expanding consistently generates the tadpole counterterm vertices at any desired loop order.

\section{Beta function of the $\MSbar$ electromagnetic coupling}
\label{app:msbar-charge}

The scale independence of the bare coupling $\alpha_0=e_0^2/(4\pi)=\mu^{2\eps}\kappa^\eps\bar\alpha\,\bar Z_\alpha$ fixes the poles of $\bar Z_\alpha=\bar Z_e^2$ in terms of the beta function.
For the pure EW contribution we use the convention of section~\ref{sec:msbar-coupling},
\begin{equation}
\beta_{D}\equiv\mu^{2}\frac{\mathrm{d}\bar\alpha}{\mathrm{d}\mu^{2}}
=-\eps\bar\alpha
+\beta_{1}\frac{\bar\alpha^{2}}{\pi}
+\beta_{2}\frac{\bar\alpha^{3}}{\pi^{2}}
+\mO(\bar\alpha^{4}).
\label{eq:msbar-electromagnetic-beta-definition}
\end{equation}
Scale independence of the bare coupling $\alpha_{0}=\mu^{2\eps}\kappa^{\eps}Z_{\alpha}\bar\alpha$, with $Z_{\alpha}=\bar Z_{e}^{2}$ and $\kappa=e^{\gamma_{E}}/(4\pi)$, gives
\begin{equation}
0=\eps
+\beta_{D}\Big[\frac{1}{\bar\alpha}+\partial_{\bar\alpha}\ln Z_{\alpha}\Big]
+\mO(\bar\alpha^3).
\label{eq:msbar-multicoupling-pole-equation}
\end{equation}
The $\mO(\bar\alpha^{3})$ term arises from the dependence of $Z_{\alpha}$ on the independent ratios of the gauge and Yukawa couplings to $\bar e$, whose running has no classical $\eps$-dependent part and starts at one loop.
Since the one-loop charge counterterm depends only on $\bar\alpha$, this term first contributes at three loops and does not affect the two-loop pole relations.
Substituting the expansion of $\bar{Z}_{\alpha}$ into eq.~\eqref{eq:msbar-multicoupling-pole-equation} gives%
\begin{equation}
z_{1,-1}=\beta_{1},\qquad
2z_{2,-2}=z_{1,-1}^{2}+\beta_{1}z_{1,-1},\qquad
2z_{2,-1}=\beta_{2}.
\label{eq:msbar-charge-pole-relations}
\end{equation}
Thus $z_{2,-2}=\beta_{1}^{2}$ is fixed by one-loop renormalization, whereas $z_{2,-1}=\beta_{2}/2$ contains the new two-loop information.
Taking the square root yields
\begin{align}
\delta\bar Z_{e,(1)}
=\frac{\bar\alpha}{\pi}\frac{\beta_{1}}{2\eps},
\qquad
\delta\bar Z_{e,(2)}
=\Big(\frac{\bar\alpha}{\pi}\Big)^{2}
\Big[\frac{3\beta_{1}^{2}}{8\eps^{2}}+\frac{\beta_{2}}{4\eps}\Big].
\label{eq:msbar-charge-counterterms-from-beta}
\end{align}
The two-loop double-pole coefficient is therefore $3/2$ times the square of the one-loop pole coefficient.\\

For $N_{c}=3$ and three fermion generations, combining the gauge-coupling beta functions through $1/\bar e^{2}=1/\bar g^{2}+1/\bar g'^{2}$ gives the electromagnetic beta function in eq.~(C1) of ref.~\cite{Mihaila:2012pz}, which refers to $\bar\alpha/\pi$ and is multiplied by $\pi$ here.
Retaining the pure EW contribution, with all SM particles active and no heavy-particle decoupling, gives
\begin{align}
\beta_{1}&=\frac{11}{12},\nn
\beta_{2}^{\mathrm{EW}}
&=\frac{1}{16\bar e^{2}}
\Big[\frac{31}{3}\bar g^{2}+\frac{113}{9}\bar g'^{2}
-\frac{13}{3}\sum_{q=u,c,\Pt}y_{q}^{2}
-\frac{7}{3}\sum_{q=d,s,b}y_{q}^{2}
-3\sum_{\ell=e,\mu,\tau}y_{\ell}^{2}\Big].
\label{eq:sm-electromagnetic-beta-coefficients}
\end{align}
Here $\bar g$ and $\bar g'$ are the $\MSbar$ $SU(2)_{L}$ and hypercharge couplings, with the latter in the normalization $Q=T^{3}+Y$.
With the tree-level relations $\bar g=\bar e/\sw$, $\bar g'=\bar e/\cw$ and $y_{f}^{2}=\bar e^{2}m_{f}^{2}/(2\sw^{2}M_{\PW}^{2})$, eq.~\eqref{eq:msbar-charge-counterterms-from-beta} reproduces eq.~\eqref{eq:msbar-charge-counterterms} at $N_{c}=3$, including all charged-fermion Yukawa terms; 
\begin{align}
\delta\bar Z_{e,(1)}
&=\frac{\bar\alpha}{\pi}\frac{11}{24\eps},\nn
\delta\bar Z_{e,(2)}
&=\Big(\frac{\bar\alpha}{\pi}\Big)^{2}
\Bigg\{\frac{121}{384\eps^{2}}
+\frac{1}{\eps}\Bigg[
\frac{31}{192\sw^{2}}+\frac{113}{576\cw^{2}}\nn
&\qquad
-\frac{13\sum_{q=u,c,\Pt}m_{q}^{2}
+7\sum_{q=d,s,b}m_{q}^{2}
+9\sum_{\ell=e,\mu,\tau}m_{\ell}^{2}}
{384\sw^{2}M_{\PW}^{2}}
\Bigg]\Bigg\},
\label{eq:msbar-charge-beta-comparison}
\end{align}
and for $\cw^{2}=M_{\PW}^{2}/M_{\PZ}^{2}$ the gauge part obeys
\begin{equation}
\frac{31}{192\sw^{2}}+\frac{113}{576\cw^{2}}
=\frac{M_{\PZ}^{2}\big(-120M_{\PW}^{2}+678M_{\PZ}^{2}\big)}
{3456M_{\PW}^{2}\big(M_{\PZ}^{2}-M_{\PW}^{2}\big)}.
\label{eq:msbar-gauge-pole-mass-conversion}
\end{equation}

\section{Evaluation of self-energies and their derivatives}
\label{app:self-energy-derivatives}

The field constants and the complex-pole expansions require derivatives of the self-energies with respect to the external invariant.
At a regular non-vanishing invariant, suppose there is a projected scalar self-energy denoted $\Sigma_T(s)$ in which two kinds of structure related to the invariant $s=p^2$ are contained, namely the inner product of the four-momenta $p\cdot l$ as well as the propagator ${1}/{\left[(l\pm p)^2 - m^2\right]^n}$, thereby necessitating converting the derivative of $s$ to input-momentum $p^\mu$
\begin{align}
\begin{split}
     \frac{\partial \Sigma_T(s)}{\partial p^2} = \frac{\partial \Sigma_T(s)}{\partial p^\mu}\frac{\partial p^\mu}{\partial p^2}= \frac{\partial \Sigma_T(s)}{\partial p^\mu}\frac{p^\mu}{2p^2}.
\end{split}
\end{align}
As for the inner product such as $p\cdot l,\; p\cdot p$ where $l$ denotes the loop momentum, we have
\begin{align}
    \frac{\partial p\cdot l}{\partial p^\mu} = l_{\mu},\qquad
    \frac{\partial p\cdot p}{\partial p^\mu} = 2p_{\mu}.
\end{align}
The derivative of a general propagator ${1}/{\left[(l\pm p)^2 - m^2\right]^n}$ writes
\begin{align}
    \frac{\partial}{\partial p^\mu}
    \frac{1}{\left[(l\pm p)^2-m^2\right]^n}
    =
    \frac{\mp 2n(l\pm p)_\mu}
    {\left[(l\pm p)^2-m^2\right]^{n+1}} \, .
\end{align}

When it comes to the vanishing external invariant, the transverse projector $P^{\mu\nu}_{\TT}(p)=g^{\mu\nu}-p^\mu p^\nu/p^2$, defined in section~\ref{sec:conventions}, introduces apparent singularities into the projected self-energy expressions as the external invariant $s=p^2$ equals zero.
Although these self-energies are theoretically regular at $s=0$, their projected expressions contain singularities that prevent direct evaluation at vanishing invariant, thereby calling for special treatment. 
Here we describe how to eliminate these singularities and evaluate these self-energies and their derivatives directly at $s=0$ through the Lorentz-contracted derivatives depicted in refs.~\cite{Davydychev:1992mt,Chen:2020xot}.

With the gauge-boson self-energy decomposed as $i\Pi^{\mu\nu}(p)= -iP_T^{\mu\nu}\Sigma_T(s)-iP_L^{\mu\nu}\Sigma_L(s),$ the scalar contractions are defined as 
\begin{align}
   A(s) &\equiv \frac{g^{\mu\nu}\Pi_{\mu\nu}(p)}{(D-1)},
   &Q(s) &\equiv \frac{p^\mu p^\nu\Pi_{\mu\nu}(p)}{(D-1)}.
\end{align}
The transverse and longitudinal self-energies projected with $P^{\mu\nu}_{\TT}(p)/(D-1)$ and $P_L^{\mu\nu}(p)$, respectively, then have the form
\begin{align}
\begin{split}
     \Sigma_T(s)  &=   -P_T^{\mu\nu}\Pi_{\mu\nu}(p)/(D-1)
  = -A(s)+\frac{Q(s)}{s}\\
  \Sigma_L(s) &=- P_L^{\mu\nu} \Pi_{\mu\nu} =-\frac{Q(s)}{s} (D-1)
\end{split}
\label{eq:self-energy-longitudinal-projection}
\end{align}
The factors of $1/s$ introduced by these projectors would persist in the coefficients of individual master integrals.
In particular, eq.~\eqref{eq:self-energy-longitudinal-projection} implies $Q(s)\sim-s\Sigma_L(s)$, so regularity of $\Sigma_L(s)$ ensures that $Q(s)$ vanishes at least linearly as $s\to0$.
The contraction at the origin is therefore defined by its limit, for which l'H\^{o}pital's rule gives
\begin{align}
   \lim_{s\to0}\frac{Q(s)}{s}
   &= Q'(0)=-\Sigma_L(0)/(D-1).
\end{align}
Here and below, primes denote derivatives with respect to $s$.
It follows that the transverse self-energy at zero momentum can be evaluated without a singular projector:
\begin{align}
   \Sigma_T(0) &= -A(0)+Q'(0),
\end{align}
in which the last term could be evaluated using $Q'(0) = \frac{1}{2D}\left.\frac{\partial^2}{\partial p^\mu\partial p_\mu} Q(p^2)\right|_{p^2=0}$~\cite{Davydychev:1992mt,Chen:2020xot}.

\paragraph{First-order derivative of $\Sigma_T(s)$ at $s=0$}
To obtain the first derivative of the transverse self-energy, we expand the longitudinal contraction as
$Q(s) = sQ'(0)+\frac{s^2}{2}Q''(0)+\mathcal{O}(s^3)$,
which implies
$\left.\frac{\mathrm{d}}{\mathrm{d}s}\frac{Q(s)}{s}\right|_{s=0}
   = \frac{1}{2}Q''(0).$
Thus, if one takes the first derivative of $\Sigma_T(s)$ in eq.~\eqref{eq:self-energy-longitudinal-projection}, it produces
\begin{align}
   \Sigma_T'(0) &= -A'(0)+\frac{1}{2}Q''(0),
   \label{eq:transverse-derivative-zero}
\end{align}
which indicates that the second order derivative in terms of $s$ at the origin is required.

\paragraph{Second-order derivative at $p^2 = 0$}
For a scalar function $F(s)$, the chain rule yields
\begin{align}
   \frac{\partial^2 F(s)}{\partial p^\mu\partial p^\nu}
   &= 2g_{\mu\nu}F'(s)+4p_\mu p_\nu F''(s).
\end{align}
Defining the momentum-space d'Alembertian by $\Box \equiv g^{\mu\nu}\frac{\partial^2}{\partial p^\mu\partial p^\nu}
   = \frac{\partial^2}{\partial p^\mu\partial p_\mu},$
we obtain
\begin{align}
   \Box F(s) &= 2D F'(s)+4s F''(s).
   \label{eq:totalDerivative}
\end{align}
For $F$ regular at the origin, the term proportional to $s$ vanishes in the limit, giving
\begin{align}
   F'(0) &= \frac{1}{2D}\left.\Box F(p^2)\right|_{p^2=0}.
   \label{eq:zeroPointDerivaive}
\end{align}

The second derivative required in eq.~\eqref{eq:transverse-derivative-zero} can be expressed in terms of momentum derivatives by applying $\Box$ twice.
The $s$-dependent term in eq.~\eqref{eq:totalDerivative} must be retained until both differentiations have been performed, since the second application of $\Box$ also differentiates its explicit factor of $s$.
Using the product rule, we find
\begin{align}
   \Box\bigl[sF''(s)\bigr]
   &= 2D F''(s)+(2D+8)sF'''(s)+4s^2F''''(s).
\end{align}
Applying eq.~\eqref{eq:totalDerivative} once more therefore gives
\begin{align}
   \Box^2 F(s)
   &= 2D\Box F'(s)+4\Box\bigl[sF''(s)\bigr] \nonumber\\
   &= 4D(D+2)F''(s)+16(D+2)sF'''(s)+16s^2F''''(s).
\end{align}
Under the regularity assumption stated above, the terms proportional to $s$ and $s^2$ vanish at the origin, yielding
\begin{align}
   F''(0)
   &= \frac{1}{4D(D+2)}\left.\Box^2 F(p^2)\right|_{p^2=0} \nonumber\\
   &= \frac{g^{\mu\nu}g^{\alpha\beta}}{4D(D+2)}
   \left.\frac{\partial^4 F(p^2)}{\partial p^\mu\partial p^\nu\partial p^\alpha\partial p^\beta}\right|_{p^2=0}.
   \label{eq:second-derivative-zero}
\end{align}
Combining eqs.~\eqref{eq:zeroPointDerivaive}, \eqref{eq:transverse-derivative-zero} and~\eqref{eq:second-derivative-zero}, we obtain
\begin{align}
   \Sigma_T'(0)
   &= \left[  - \frac{\Box A(p^2)}{2D}+\frac{\Box^2 Q(p^2)}{8D(D+2)}
   \right]_{p^2=0}.
\end{align}
This expression involves only momentum derivatives of the scalar contractions of the unprojected self-energy and contains no inverse powers of $s$.
As for the fermion self-energies which contain singularities introduced by projectors, their direct evaluation at $s=0$ could also be accomplished with the same prescription described here.

\bibliographystyle{JHEP}
\bibliography{references}

\end{document}